\documentclass[
    aps,
    prd,
    10pt,
    onecolumn,
    superscriptaddress,
    nofootinbib,
    notitlepage,
    longbibliography
]{revtex4-2}

\usepackage[T1]{fontenc}
\usepackage[utf8]{inputenc}
\usepackage{lmodern}
\usepackage{microtype}

\usepackage{amsmath,amssymb,amsthm,mathtools,bm}
\usepackage{graphicx,booktabs}

\usepackage{xcolor}
\definecolor{navy}{RGB}{0,0,128}

\usepackage[
    colorlinks=true,
    linkcolor=navy,
    citecolor=navy,
    urlcolor=navy,
    filecolor=navy
]{hyperref}

\usepackage{orcidlink}

\hypersetup{
    pdftitle={The Hidden Electrodynamics of Black Holes: Thermodynamic Reconstruction and Causal Rigidity},
    pdfauthor={Ariel Guzmán},
    pdfsubject={Einstein nonlinear electrodynamics,
    inverse thermodynamics and characteristic optics},
    pdfkeywords={nonlinear electrodynamics,
    black-hole thermodynamics,
    Fresnel characteristics,
    inverse reconstruction,
    causal rigidity}
}

\newtheorem{theorem}{Theorem}

\newtheorem{proposition}{Proposition}
\newtheorem{corollary}{Corollary}

\newcommand{\LH}{\mathcal L}
\newcommand{\HH}{\mathcal H}

\newcommand{\GN}{G_{\!N}}
\newcommand{\PL}{P_\Lambda}
\newcommand{\dd}{\mathrm d}

\newcommand{\Qv}{\bm Q}
\newcommand{\hv}{\bm h}
\newcommand{\mA}{\mathsf A}
\newcommand{\mM}{\mathsf M}

\begin{document}

\title{The Hidden Electrodynamics of Black Holes: Thermodynamic Reconstruction and Causal Rigidity}

\author{Ariel Guzm\'an\orcidlink{0009-0008-3844-1203}}
\email{ariel.guzman@estudiantes.uv.cl}
\affiliation{Instituto de Física y Astronomía, Universidad de Valpara\'iso, Avenida Gran Breta\~na 1111, Valpara\'iso, Chile}

\date{\today}

\begin{abstract}
To what extent does the thermodynamics of a black hole determine the field theory that sustains it? For static, spherically symmetric dyonic black holes in four-dimensional Einstein gravity coupled to regular two-invariant nonlinear electrodynamics, we show that independent first- and second-order charge derivatives of the Hawking temperature, at fixed horizon area, pressure, and matter couplings, determine the electromagnetic principal symbol on nonzero aligned backgrounds. For $\mathcal{L}_S>0$, a symmetric matrix pencil provides a necessary and sufficient criterion for nondegenerate causal propagation, while restriction to a single charge ray and its full first-order response leaves one normal constitutive curvature undetermined. At ordinary positive-temperature isothermal critical points, causality yields the sharp bound $0<\pi r_c T_c\leq 1/3$, whose saturation permits an arbitrarily small positive transverse speed of the complementary polarization. On open convex invariant domains, an affine upper bound along a complete line forces a regular causal Lagrangian with $\mathcal{L}_S>0$ to be affine. Finite field intervals, however, retain sufficient constitutive freedom to support distinct optical structures on the same equal-charge Reissner--Nordstr\"om--anti-de Sitter geometry. We establish conditions for optical uniqueness and stable trapping, together with sharp propagation and capture bounds. With the geometry and charge calibration fixed, exact boundary return times recover the normal curvature on the accessible monotone branch. Nevertheless, infinite-dimensional families of smooth causal theories remain indistinguishable through boundary ray measurements despite differing outside the event horizon. Real analyticity restores curvature uniqueness throughout the common connected field interval, but leaves higher normal constitutive derivatives undetermined.
\end{abstract}

\maketitle

\section{Introduction}

Can two black holes with the same geometry and the same thermodynamics along a fixed charge ray transmit electromagnetic disturbances differently? In Einstein gravity coupled to nonlinear electrodynamics (NLED), the stress tensor depends on the Lagrangian and its first derivatives, whereas characteristic propagation also probes its Hessian. The answer therefore depends on which variations of the equilibrium state are known. We ask what can be inferred from the charge dependence of the Hawking temperature and what remains undetermined when only one charge ratio is accessible.

Black-hole mechanics, Hawking radiation, and the Euclidean and Noether-charge formulations relate equilibrium quantities to gravitational dynamics~\cite{Bardeen1973,Bekenstein1973,Hawking1975,GibbonsHawking1977,Wald1993,IyerWald1994}. In anti-de Sitter (AdS) spacetime the cosmological constant supplies a thermodynamic pressure~\cite{Kastor2009,KubiznakMann2012,KubiznakReview2017}. Dyonic black holes provide two independently variable electromagnetic fluxes~\cite{Bokulic2021,Croney2025,Croney2026}. This combination allows neighboring equilibria to be compared at fixed horizon area, pressure, and matter couplings.

Abe et al.~\cite{Abe2026} used electromagnetic causality to derive monotonicity properties of the extremal mass-to-charge ratio and of the entropy divided by the mass squared at fixed mass-to-charge ratio. Related constraints on black-hole structure and thermodynamics were studied in Refs.~\cite{RussoTownsend2026,BabaeiBH2026}. Our input is the Hawking temperature on an open patch of the two-charge plane. We show how its first and second derivatives determine both electromagnetic polarization cones on a regular nonzero aligned background whenever the characteristic factors are real and nondegenerate.

The choice of data distinguishes this problem from reconstructing a Lagrangian from a prescribed geometry~\cite{Bokulic2024}. Dyonic regularity conditions~\cite{Bokulic2026} and methods for computing thermodynamics without an explicit metric in dilatonic models~\cite{YangLuLu2026} address other aspects of the relation between the field equations and equilibrium. In our setting the horizon equation fixes the electromagnetic energy density. Independent variations of both fluxes then probe its full Hessian. Along a single charge ray, even knowledge of both first derivatives leaves one normal second derivative free.

The characteristic theory of NLED~\cite{BornInfeld1934,Plebanski1970,Boillat1970,Novello2000,ObukhovRubilar2002} and Hamiltonian treatments of birefringence~\cite{Mezincescu2024} relate a given constitutive law to its dispersion relations. Recent work has further clarified the two optical cones and the principal symbol~\cite{BretonAcevedo2024,GoulartBittencourt2026}. We express the characteristic equation as a symmetric generalized eigenvalue problem whose matrices are fixed by thermal derivatives. This gives a thermodynamic form of the causal inequalities~\cite{ShabadUsov2011,Schellstede2016,Abalos2015,RussoTownsend2024}. At an ordinary positive-temperature isothermal critical point, the associated Rayleigh quotient bounds the dimensionless temperature. Saturation fixes the flux mode while allowing the complementary polarization to have an arbitrarily small positive transverse speed.

The constitutive freedom left by restricted data depends on the domain of causality. Classifications based on birefringence, duality, or analyticity~\cite{RussoTownsend2023,RussoSelfDual2024,RussoDualities2024,BabaeiPhiParity2026} motivate a separate question. Can a causal theory agree with an affine law along an entire line of invariants? Combining convexity~\cite{Rockafellar1970} with the strong-field causal inequality, we prove that even an affine upper bound along one complete line forces the Lagrangian to be affine throughout the open convex domain. A smooth counterexample shows why a half-line is insufficient.

Equal-charge dyonic Reissner--Nordstr{\"o}m (RN) solutions in one-invariant theories are known~\cite{RussoTownsend2026,Bronnikov2017,Bronnikov2026}. Russo and Townsend~\cite{RussoTownsend2026} also analyzed their characteristics and the strong-field obstruction in Born-type models. Polarization-dependent shadows and multiple light rings have been studied in Refs.~\cite{DePaula2026,Liu2020,Guo2023,MurkSoranidis2024}. Reference~\cite{Guzman2026} constructs causal families from an affine-separable constitutive ansatz and studies spectral restrictions on the magnetic axis. The reconstruction here requires no such ansatz and determines a local constitutive response from equilibrium data. References~\cite{GuzmanRotating2026,FathiGuzman2026} investigate critical curves in a rotating solution and a causal magnetic model, respectively. Here we hold the RN--AdS metric and the equilibrium data along the equal-charge ray fixed. Within the full smooth class matching the Maxwell first derivatives and value on that ray, we identify the free curvature, derive conditions for a unique circular ray, and construct stable trapping under open-neighborhood causality.

Boundary reconstruction in AdS uses returning null rays to infer the accessible geometry~\cite{Hammersley2006,Bilson2008}. With the geometry and charge calibration fixed, the unknown in our Abel inversion is the electromagnetic curvature. We construct smooth causal families with distinct exterior curvatures and identical returning-ray data. Real analyticity extends curvature uniqueness beyond the accessible branch but leaves higher normal derivatives undetermined.

Sections~\ref{sec:framework}--\ref{sec:hidden} develop the reconstruction and its ambiguity. Sections~\ref{sec:rigidity}--\ref{sec:trapping} establish rigidity, criticality, and sharp optical bounds. Section~\ref{sec:boundary} treats boundary data. Sections~\ref{sec:discussion} and~\ref{sec:conclusions} discuss the results and conclude. Appendices~\ref{app:genericoptics}--\ref{app:causal} derive the characteristic and causal criteria.

\section{Gravitational and constitutive framework}\label{sec:framework}

We use metric signature $(-,+,+,+)$ and units $c=\hbar=k_B=1$. Consider four-dimensional minimally coupled Einstein--NLED with
\begin{equation}\label{eq:action}
I=\frac1{16\pi\GN}\int\!\sqrt{-g}\,(R-2\Lambda)\,\dd^4x
+\int\!\sqrt{-g}\,\LH(S,P)\,\dd^4x,\quad \Lambda=-\frac3{\ell^2},
\end{equation}
where $S=-F_{\mu\nu}F^{\mu\nu}/4$ and $P=-F_{\mu\nu}{}^\star F^{\mu\nu}/4$. We choose the spacetime orientation and sign of the radial fields so that $P=EB$; reversing this convention replaces $P$ by $-P$ and the corresponding odd constitutive derivatives accordingly. For the aligned radial fields of a static dyonic solution,
\begin{equation}
S=\tfrac12(E^2-B^2),\qquad P=EB,\qquad
D=\frac{Q_e}{r^2},\qquad B=\frac{Q_m}{r^2}.
\end{equation}
With Maxwell normalization $\LH(0,0)=0$, $\LH_S(0,0)=1$ and $\LH_P(0,0)=0$, the weak-field Hamiltonian is $(D^2+B^2)/2+o(D^2+B^2)$. A nonzero constant axion coefficient instead requires a shifted electric flux. The electric partial Legendre transform is
\begin{equation}\label{eq:legendre}
D=\LH_E(E,B),\qquad \HH(D,B)=E D-\LH(E,B),\qquad
\HH_D=E,\quad \HH_B=-\LH_B.
\end{equation}
Subscripts denote partial derivatives with other arguments fixed. Unless stated otherwise, the constitutive functions are $C^2$ and $\HH_{DD}>0$ on the patch, ensuring a locally regular electric Legendre map. Varying the matter action gives $\nabla_\mu(\LH_SF^{\mu\nu}+\LH_P{}^\star F^{\mu\nu})=0$, with $\nabla_\mu{}^\star F^{\mu\nu}=0$ from the Bianchi identity, and $T_{\mu\nu}=\LH_S F_{\mu\rho}F_\nu{}^\rho+(\LH-P\LH_P)g_{\mu\nu}$. The radial flux laws follow with charges defined as fluxes divided by $4\pi$; the energy density in the aligned frame is $ED-\LH=\HH$, and $T^t{}_t=T^r{}_r=-\HH$. The pressure $\PL$ is distinct from the electromagnetic invariant $P$.

Let
\begin{equation}\label{eq:metric}
\dd s^2=-f(r)\dd t^2+\frac{\dd r^2}{f(r)}+r^2\dd\Omega_2^2,\qquad
f(r)=1-\frac{2\GN m(r)}r+\frac{r^2}{\ell^2},
\end{equation}
with $m'(r)=4\pi r^2\HH(Q_e/r^2,Q_m/r^2)$ and a regular, nonextremal outer horizon $r_h>0$. Write $\HH_h=\HH(Q_e/r_h^2,Q_m/r_h^2)$. The horizon condition $f(r_h)=0$ and the Einstein equation for $m'(r_h)$ determine the Hawking temperature locally through $T_H=f'(r_h)/(4\pi)$. When the exterior electromagnetic energy integral converges, integrating the mass equation from $r_h$ to infinity also determines the asymptotic mass $M$. With the flux normalization adopted above, the mass and horizon quantities take the form
\begin{align}\label{eq:state}
M(r_h,\Qv)&=\frac{r_h}{2\GN}\left(1+\frac{r_h^2}{\ell^2}\right)
+4\pi\!\int_{r_h}^{\infty}x^2\HH(Q_e/x^2,Q_m/x^2)\dd x,\\
T_H(r_h,\Qv)&=\label{eq:hawkingtemp}\frac{1+3r_h^2/\ell^2-8\pi\GN r_h^2\HH_h}{4\pi r_h},\quad
S_H=\frac{\pi r_h^2}{\GN},\quad V=\frac{4\pi r_h^3}{3},\quad
\PL=\frac{3}{8\pi\GN\ell^2}.
\end{align}
At fixed matter couplings, these parametric equations define $M$ as enthalpy and the fixed-flux Gibbs potential $G=M-T_HS_H$ on each smooth equilibrium branch. The enthalpy and thermodynamic volume follow the conventional extended-phase-space interpretation \cite{Cvetic2011,Mann2026}. Charge-sector ensembles, Euclidean boundary terms, and their differences from fixed-potential or cavity constructions are discussed in Refs.~\cite{Braden1990,HawkingRoss1995,MiskovicOlea2008,Bokulic2021,Wang2019}.

The reconstruction uses a calibrated family $T_H(r_h,Q_e,Q_m)$ at fixed $\PL$ and matter couplings, with common time and flux normalizations and fixed $\GN$. We assume an open chart of nonextremal outer-horizon equilibria on a common exterior Legendre branch with the same boundary conditions. The horizon fixes the mass integration constant; the Maxwell weak-field limit ensures convergence of the exterior energy integral. Differentiation at fixed $r_h$ compares neighboring equilibria of equal horizon area.

\section{Thermodynamic reconstruction}\label{sec:general}
\subsection{The constitutive two-jet}
Write $\Qv=(Q_e,Q_m)^{\mathsf T}$ and $\hv=(D,B)^{\mathsf T}=\Qv/r_h^2$. By Eq.~\eqref{eq:hawkingtemp}, differentiation at fixed $r_h,\PL$ gives the matrix identities
\begin{equation}\label{eq:jetmaster}
\nabla_{\hv}\HH=-\frac{r_h}{2\GN}\nabla_{\Qv}T_H,\qquad
\operatorname{Hess}_{\hv}\HH=-\frac{r_h^3}{2\GN}\operatorname{Hess}_{\Qv}T_H.
\end{equation}

Equation~\eqref{eq:hawkingtemp} fixes $\HH_h$ as well. The temperature and its five independent first- and second-order charge derivatives therefore specify the local two-jet of $\HH$. This is the constitutive information needed for the characteristic problem.

To reconstruct the invariant derivatives entering the principal symbol, set $E=\HH_D$ and $\mathcal W=E^2+B^2$. The first derivatives satisfy
\begin{equation}\label{eq:firstinv}
\begin{pmatrix}E&B\\-B&E\end{pmatrix}
\begin{pmatrix}\LH_S\\\LH_P\end{pmatrix}
=\begin{pmatrix}D\\-\HH_B\end{pmatrix},\qquad
\LH_S=\frac{ED+B\HH_B}{\mathcal W},\quad
\LH_P=\frac{BD-E\HH_B}{\mathcal W}.
\end{equation}
For $\mathcal W>0$, the invariants $(S,P)$ form local coordinates on the aligned $(E,B)$ plane. Their Jacobian is
\begin{equation}\label{eq:Jinv}
\mathsf J=\frac{\partial(S,P)}{\partial(E,B)}
=\begin{pmatrix}E&-B\\B&E\end{pmatrix},\qquad \det\mathsf J=\mathcal W.
\end{equation}
Differentiating the partial Legendre transform yields
\begin{equation}\label{eq:EHess}
\operatorname{Hess}_{E,B}\LH=
\begin{pmatrix}
\HH_{DD}^{-1} &-\HH_{DB}/\HH_{DD}\\
-\HH_{DB}/\HH_{DD}&-\HH_{BB}+\HH_{DB}^2/\HH_{DD}
\end{pmatrix}.
\end{equation}
The second-order chain rule gives
\begin{equation}\label{eq:invariantHess}
\operatorname{Hess}_{S,P}\LH
=\mathsf J^{-\mathsf T}
\left[\operatorname{Hess}_{E,B}\LH-\LH_S
\begin{pmatrix}1&0\\0&-1\end{pmatrix}
-\LH_P\begin{pmatrix}0&1\\1&0\end{pmatrix}\right]
\mathsf J^{-1}.
\end{equation}

\begin{theorem}[Thermodynamic determination of the electromagnetic characteristics]\label{thm:pleb}
Let a $C^2$ temperature family $T_H(r_h,Q_e,Q_m)$ be generated by a regular two-invariant Einstein--NLED theory on an open charge neighborhood at fixed $r_h$, $\PL$, and matter couplings. At a state with $\mathcal W>0$ and $\HH_{DD}>0$, the two first and three independent second charge derivatives of $T_H$ determine the local electromagnetic constitutive tensor and its principal symbol. Wherever the Fresnel quartic has real, nondegenerate quadratic factors, they determine both local polarization cones.
\end{theorem}
\begin{proof}

The thermal derivatives in Eq.~\eqref{eq:jetmaster} determine $E=\HH_D$ and the electric Legendre Hessian. Since $\mathcal W>0$, the invariant chart is invertible; Eqs.~\eqref{eq:firstinv} and~\eqref{eq:invariantHess} then give $\LH_S,\LH_P,\LH_{SS},\LH_{SP},\LH_{PP}$. At fixed metric, the excitation tensor $\mathcal P^{\mu\nu}=\LH_SF^{\mu\nu}+\LH_P{}^\star F^{\mu\nu}$ has variation
\begin{equation}\label{eq:constitvariation}
\begin{split}
\delta\mathcal P^{\mu\nu}={}&\LH_S\delta F^{\mu\nu}+\LH_P{}^\star\delta F^{\mu\nu}
-\frac12\bigl(\LH_{SS}F^{\mu\nu}+\LH_{SP}{}^\star F^{\mu\nu}\bigr)
F^{\alpha\beta}\delta F_{\alpha\beta}\
-\frac12\bigl(\LH_{SP}F^{\mu\nu}+\LH_{PP}{}^\star F^{\mu\nu}\bigr)
{}^\star F^{\alpha\beta}\delta F_{\alpha\beta}.
\end{split}
\end{equation}
Insert $\delta F_{\mu\nu}=k_\mu a_\nu-k_\nu a_\mu$ into $k_\mu\delta\mathcal P^{\mu\nu}=0$. After imposing the Bianchi identity and removing gauge freedom, this system defines the electromagnetic principal symbol and Fresnel quartic \cite{Boillat1970,ObukhovRubilar2002}. Their coefficients depend on the reconstructed constitutive derivatives and background field, so their quadratic factors are fixed wherever they are real and nondegenerate. Appendix~\ref{app:genericoptics} derives the transverse system directly.
\end{proof}

The cones are determined up to conformal rescaling and interchange of polarizations. An open calibrated temperature patch fixes $\HH$ pointwise and hence its regular Legendre inverse, whereas an isolated temperature fixes only its value. At $E=B=0$ the invariant Jacobian vanishes and the zero-field response is insensitive to the invariant Hessian; nonzero null tensors are treated separately in Appendix~\ref{app:causal}. The charge derivatives refer to continuous classical fluxes; quantized magnetic charge would require a limiting or ensemble prescription.

\subsection{A symmetric principal-symbol pencil and the Rayleigh bound}\label{sec:pencil}
When $\LH_S>0$, the optical problem admits a symmetric generalized eigenvalue formulation. Define
\begin{equation}\label{eq:generaldata}
\bm p=\nabla_{\hv}\HH=(E,\HH_B)^{\mathsf T},\qquad
\mM=\operatorname{Hess}_{\hv}\HH,\qquad K=\hv^{\mathsf T}\bm p,
\end{equation}
and define $\hv_\perp=(-B,D)^{\mathsf T}$. The aligned constitutive equations give
\begin{equation}\label{eq:Afirst}
\mA=\frac1{\LH_S}
\begin{pmatrix}1&-\LH_P\\-\LH_P&\LH_S^2+\LH_P^2\end{pmatrix},\qquad
\mA\hv=\bm p,\qquad \det\mA=1.
\end{equation}
Since $K=\LH_S(E^2+B^2)>0$, the same matrix is obtained directly from the thermal gradient,
\begin{equation}\label{eq:Afromjet}
\mA=\frac{\bm p\bm p^{\mathsf T}+\hv_\perp\hv_\perp^{\mathsf T}}{K}.
\end{equation}

\begin{theorem}[Reconstructed optical pencil and thermodynamic Rayleigh principle]\label{thm:rayleigh}
For a $C^2$ Pleba\'nski theory on an aligned, nonzero field patch with $\LH_S>0$ and a regular electric Legendre map, let $\mA$ and $\mM$ be given by Eqs.~\eqref{eq:generaldata} and~\eqref{eq:Afromjet}. The transverse factors $\kappa$, equal to $v_\perp^2/c^2$ for propagating modes, are the generalized eigenvalues
\begin{equation}\label{eq:opticpencil}
\det(\kappa\mA-\mM)=0.
\end{equation}
For the real ordered roots $\kappa_\mathrm{min}\le\kappa_\mathrm{max}$,
\begin{equation}\label{eq:rayleigh}
\kappa_\mathrm{min}\le\frac{J}{K}\le\kappa_\mathrm{max},\qquad
J=\hv^{\mathsf T}\mM\hv.
\end{equation}
The optical bounds $0<\kappa_{\mathrm{min}}\le\kappa_{\mathrm{max}}\le1$ hold if and only if $\mM>0$ and $\mA-\mM\succeq0$ on the sampled field patch.
\end{theorem}
\begin{proof}
Equation~\eqref{eq:Afirst} makes $\mA$ symmetric positive definite with unit determinant. The expression in Eq.~\eqref{eq:Afromjet} satisfies $\mA\hv=\bm p$ and has determinant one because $\det[\bm p,\hv_\perp]=K$. For uniqueness, use the orthonormal basis along $\hv$ and $\hv_\perp$. The condition $\mA\hv=\bm p$ fixes the first column, symmetry fixes the first row, and the positive first diagonal entry lets the determinant condition fix the remaining entry. The transverse Maxwell system in Appendix~\ref{app:genericoptics} gives Eq.~\eqref{eq:opticpencil} through the polynomial identity proved in Appendix~\ref{app:nonCX}. Since $\mA\hv=\bm p$, the generalized Rayleigh quotient is
\begin{equation}\label{eq:rayratio}
\frac{J}{K}=\frac{\hv^{\mathsf T}\mM\hv}{\hv^{\mathsf T}\mA\hv}.
\end{equation}
The generalized Rayleigh--Ritz principle gives Eq.~\eqref{eq:rayleigh}, including coincident roots. Since $\mA$ is positive definite, all generalized eigenvalues lie in $(0,1]$ precisely when the quadratic forms satisfy $0\prec\mM\preceq\mA$. \qedhere
\end{proof}

For distinct roots, the Rayleigh weights are the squared components of $\hv$ in an $\mA$-orthonormal generalized eigenbasis, divided by $K$. Theorem~\ref{thm:rayleigh} and Eq.~\eqref{eq:jetmaster} give the following thermal criterion at a regular nonzero state with $\LH_S>0$:
\begin{equation}\label{eq:thermalcausal}
\boxed{
0\prec -\frac{r_h^3}{2\GN}\operatorname{Hess}_{\Qv}T_H\preceq
\frac{\bm p\bm p^{\mathsf T}+\hv_\perp\hv_\perp^{\mathsf T}}{\hv^{\mathsf T}\bm p},\qquad
\bm p=-\frac{r_h}{2\GN}\nabla_{\Qv}T_H.
}
\end{equation}

With positive denominator, a violation of either matrix inequality rules out positive causal electromagnetic cones in this class. A constant axion term $\theta P$ shifts $D$ by $\theta B$ and $Q_e$ by $\theta Q_m$; its contribution to the characteristic equation vanishes by the Bianchi identity. The flux convention must therefore be common to the thermal data.

\subsection{What a single charge ray leaves undetermined}\label{sec:rayambiguity}
\begin{proposition}[Local nonuniqueness of radial thermal data]\label{prop:rayambiguity}
Let a nonzero fixed-charge ray in the $(D,B)$ plane lie in a regular constitutive patch where $\mathcal W>0$, $\HH_{DD}>0$, and $\LH_S>0$. Assume that a single invertible constitutive chart covers a neighborhood of the segment under consideration. On any compact subinterval of that ray there exist arbitrarily small constitutive deformations of the same regularity, generated by smooth bumps leaving the full radial temperature curve and its two first fixed-area charge derivatives unchanged, but changing the transverse characteristic polynomial at points in the subinterval.
\end{proposition}
\begin{proof}
Let $\bm n$ be a constant unit vector orthogonal to the ray and $b_0$ a smooth bump supported in the regular patch, nonzero at a chosen ray point. Define
\begin{equation}\label{eq:raydeformation}
\HH_\epsilon(\hv)=\HH(\hv)+\frac{\epsilon}{2}\,b_0(\hv)(\bm n^{\mathsf T}\hv)^2.
\end{equation}
On the ray $\bm n^{\mathsf T}\hv=0$, so the Hamiltonian and its entire first jet agree with the original. By Eqs.~\eqref{eq:hawkingtemp} and \eqref{eq:jetmaster}, the full radial temperature curve and both first charge derivatives are identical. Meanwhile, on the ray
\begin{equation}\label{eq:rayvariation}
\mA_\epsilon=\mA,\qquad
\mM_\epsilon=\mM+\epsilon b_0\bm n\bm n^{\mathsf T},\qquad
\delta(\kappa_1+\kappa_2)=\epsilon b_0\,\bm n^{\mathsf T}\mA^{-1}\bm n.
\end{equation}

Since $\mA$ is positive definite, $\bm n^{\mathsf T}\mA^{-1}\bm n>0$. The trace changes wherever $\epsilon b_0\ne0$, while $K,J$ remain fixed. Sufficiently small $|\epsilon|$ on the compact support preserves the regular electric Legendre map and the invariant chart. Inverting $E=\partial_D\HH_\epsilon$ and setting $\LH_\epsilon=ED-\HH_\epsilon$ gives a two-invariant law of the original regularity. Strict causal inequalities persist if they have a positive margin on the support; luminal equalities need a separate argument. The construction lies in a single chart and preserves the background and boundary conditions along the ray.
\end{proof}
Once the temperature and both independent first-order charge derivatives are fixed along the ray, the only undetermined component of the Hamiltonian Hessian is the normal--normal component. The temperature restricted to the ray alone need not determine even the normal first derivative.

\section{Constitutive degeneracy and perturbative equivalence}
\label{sec:hidden}

\subsection{Classification on the equal-charge branch}

On a common regular constitutive branch with fixed flux conventions, fixing the first constitutive jet fixes the background electromagnetic field and its stress tensor. To classify the remaining optical freedom explicitly, take $Q_e=Q_m=Q\ne0$ and define $P_h=Q^2/r_h^4$. On the equal-charge branch,
\begin{equation}
 E=B=D=Q/r^2,\quad S=0,\quad P=Q^2/r^4.
\end{equation}
Assume a smooth Lagrangian on a neighborhood of the sampled interval with the Maxwell first jet: $\LH(0,P)=0$, $\LH_S(0,P)=1$ and $\LH_P(0,P)=0$ (the last identity follows from the first). Equal-charge RN backgrounds are known in one-invariant NLED \cite{Bronnikov2017,Bronnikov2026,RussoTownsend2026}; the following classification concerns their independent constitutive response.

\begin{theorem}[Classification and realization on the equal-charge branch]
\label{thm:realization}
Every smooth Maxwell-matching Lagrangian has the local representation
\begin{equation}\label{eq:normalform}
 \LH=S+\tfrac12\mathcal F(P)S^2+S^3\mathcal R(S,P),
\end{equation}
where $\mathcal F(P)=\LH_{SS}(0,P)$ is the normal curvature and $\mathcal R$ is smooth. Its background metric and equilibrium data on the equal-charge branch are independent of $\mathcal F,\mathcal R$. Its transverse characteristic factors are
\begin{equation}\label{eq:kappaF}
 \kappa_1=1,\qquad
 \kappa_2=\frac{1-P\mathcal F(P)}{1+P\mathcal F(P)}.
\end{equation}
On the regular electric Legendre branch, positive causal factors are equivalent to $0\le P\mathcal F(P)<1$. Every smooth function $0<\kappa(P)\le1$ on $0<P\le P_h$ for which
\begin{equation}\label{eq:inverseF}
 \mathcal F(P)=\frac{1-\kappa(P)}{P[1+\kappa(P)]}
\end{equation}
extends smoothly to a neighborhood of $[0,P_h]$ is realized by Eq.~\eqref{eq:normalform} with $\mathcal R=0$. This is an on-background statement.
\end{theorem}

\begin{proof}
Taylor's formula gives
$\LH-S=S^2\int_0^1(1-t)\LH_{SS}(tS,P)\,\dd t$,
which yields Eq.~\eqref{eq:normalform} by one further Taylor expansion. On the branch, $D=\LH_E=E$, $\HH=ED-\LH=Q^2/r^4$ and $\HH_B=B$. Moreover, the stress tensor
$T_{\mu\nu}=\LH_S F_{\mu\rho}F_\nu{}^\rho+(\LH-P\LH_P)g_{\mu\nu}$
is exactly Maxwell's since $\LH_S=1$ and $\LH=\LH_P=0$ on the branch. Integrating the mass equation gives
\begin{equation}\label{eq:RN}
 f=1-\frac{2\GN M}{r}
 +\frac{8\pi\GN Q^2}{r^2}
 +\frac{r^2}{\ell^2}.
\end{equation}
The equilibrium mass, temperature, entropy, volume, and fixed-flux Gibbs potential obtained from Eqs.~\eqref{eq:state} and \eqref{eq:hawkingtemp} agree for fixed $Q,\ell,r_h$. The first independent charge derivatives of the temperature also agree by Eq.~\eqref{eq:jetmaster}; the second need not.

On the branch the invariant Hessian equals $\operatorname{diag}(\mathcal F,0)$. The aligned electric and magnetic derivatives are $\LH_{EE}=1+z$, $\LH_{EB}=-z$, $\LH_{BB}=-1+z$, with $z=P\mathcal F(P)$. The Legendre identities give
\begin{equation}\label{eq:Mbranch}
 \mA=\mathsf I,\qquad
 \mM=\frac{1}{1+z}
 \begin{pmatrix}
 1&z\\
 z&1
 \end{pmatrix}.
\end{equation}
The eigenvectors are proportional to $(1,1)$ and $(1,-1)$, respectively. Regularity requires $1+z>0$; the roots are those of Eq.~\eqref{eq:kappaF}. Requiring both in $(0,1]$ gives $0\le z<1$. Inverting the second root proves Eq.~\eqref{eq:inverseF}, including sufficiency by direct substitution. Smoothness at the origin implies $\kappa=1+O(P)$; the converse requires the stated regular extension. A parity-invariant extension additionally requires $\mathcal F$ to be even. No field-dependent parameters are introduced.
\end{proof}

The second-order freedom is one function, $\mathcal F$, whereas higher normal derivatives remain free subject to further physical restrictions. In particular, $S^3\mathcal R$ starts at cubic order in perturbations of the equal-charge background, including mixed metric--electromagnetic variations.

A single normal charge curvature resolves the optical ambiguity on the equal-charge branch. Set $\bm n=(1,-1)^{\mathsf T}/\sqrt{2}$. Equations~\eqref{eq:jetmaster} and~\eqref{eq:Mbranch} imply
\begin{equation}\label{eq:normalcharge}
 \kappa_2=-\frac{r_h^3}{2\GN}
 \bm n^{\mathsf T}
 (\operatorname{Hess}_{\Qv}T_H)\bm n.
\end{equation}
Measuring this curvature as a function of $r_h$ recovers $\mathcal F$ over the sampled field interval. The higher-order remainder $\mathcal R$ remains undetermined by the entire two-jet.

\subsection{Equivalence on a general regular branch}

For smooth constitutive laws, let $\Gamma$ be a smooth embedded constitutive curve away from $E^2+B^2=0$, with local coordinates $(t,n)$ such that $\Gamma=\{n=0\}$. Iterated Taylor division identifies the kernel of $k$-jet restriction with the ideal $(n^{k+1})$: the two Lagrangians agree through order $k$ on $\Gamma$ if and only if
$\Delta\LH=n^{k+1}\mathcal R(t,n)$,
where $\mathcal R$ is smooth. This local ideal is independent of the choice of transverse coordinate.

For a regular Legendre branch with common flux and time conventions, Eqs.~\eqref{eq:hawkingtemp} and~\eqref{eq:jetmaster} identify equality of $T_H$ and both fixed-area charge slopes along a ray with equality of $\HH,\nabla\HH$. Legendre inversion and the invariant chart give equality of the first Lagrangian jets on the common field curve. Conversely, matching first jets gives identical background fields, stress and branch thermodynamics at common mass integration constant and boundary conditions. Matching the metric alone is weaker.

Once the first jets agree, differentiating their gradient difference tangentially shows that the Hessian difference annihilates the tangent to the common curve. In flux coordinates the symmetric difference is therefore $a(t)\bm n\bm n^{\mathsf T}$, with $\bm n$ normal to the ray. By Eq.~\eqref{eq:rayvariation}, equality of the unordered characteristic factors forces $a=0$ when $\mA>0$. Within this fixed-first-jet class, equality of the two factors is equivalent to equality of the two-jets.

For a smooth spacetime perturbation of a common solution, $n=O(\epsilon)$ and $\sqrt{-g_\epsilon}=O(1)$. Equality of $k$-jets thus places the first possible bulk-action difference at order $\epsilon^{k+1}$, including mixed metric--matter variations. Equality of actions with boundary terms additionally requires matching those terms to the same order. Conversely, equality of all local bulk Taylor densities through order $k$ implies equality of normal jets when arbitrary normal variations are allowed. Integrated actions modulo total derivatives carry less information; the constant axion term $\theta P$ illustrates the relevance of a common flux and boundary convention.

\subsection{Quadratic bulk action}
\label{sec:dynamics}

The second jet also fixes the quadratic bulk action. Let $(\bar g,\bar F_{\mu\nu})$ be a common equal-charge solution. For a smooth one-parameter perturbation $(g_\epsilon,F_{\epsilon\mu\nu})$, write $S_\epsilon=\epsilon s_1+O(\epsilon^2)$ and $P_\epsilon=\bar P+O(\epsilon)$. The difference of the two actions for Maxwell-matching theories with $\mathcal F_a$ and $\mathcal F_b$ has quadratic coefficient
\begin{equation}\label{eq:quadratic}
 [I_a-I_b]_{\epsilon^2}
 =\frac12\int\sqrt{-\bar g}\,
 [\mathcal F_a(\bar P)-\mathcal F_b(\bar P)]
 s_1^2\,\dd^4x.
\end{equation}
Here $s_1$ includes both metric and electromagnetic perturbations; explicitly
$s_1=-\bar F^{\mu\nu}\delta F_{\mu\nu}/2
-\bar F_{\mu\rho}\bar F_\nu{}^\rho\delta g^{\mu\nu}/2$.
The formula follows directly by expanding Eq.~\eqref{eq:normalform}, without imposing perturbation parity or introducing a test-field potential. For compactly supported perturbations this is an equality of bulk action coefficients; for other perturbations the boundary action and admissible boundary conditions must also be specified.

\section{Causality and constitutive rigidity}\label{sec:rigidity}

Causality on the background constrains the optical factors there; causality on an open constitutive neighborhood also constrains their continuation to nearby invariant values. For a regular Pleba\'nski theory with $\LH_S>0$, the latter condition requires a positive-semidefinite invariant Hessian and the strong-field inequality $\LH_S-\mathcal U>0$ \cite{ShabadUsov2011,Schellstede2016,RussoTownsend2024}, where $\mathcal U=B^2\LH_{SS}-2EB\LH_{SP}+E^2\LH_{PP}$ in an aligned frame. Appendix~\ref{app:causal} gives the equivalent matrix test for nondegenerate cones, including coincident and luminal factors. The associated optical potentials are studied in Sec.~\ref{sec:trapping}.

\begin{theorem}[Concavity obstruction]\label{thm:concavity}
Suppose Eq.~\eqref{eq:normalform} is smooth and causal on an open neighborhood of each point of a connected segment of the Maxwell-matching branch. Then $\mathcal F\ge0$ there. On every connected subinterval where $\mathcal F>0$, the reciprocal $\mathcal G=1/\mathcal F$ satisfies
\begin{equation}\label{eq:concavity}
\boxed{
\mathcal G''\le0,\qquad \mathcal G>P\quad(P>0).
}
\end{equation}
Primes on $\mathcal G$ denote derivatives with respect to $P$. For $P>0$, equivalently $[P(1+\kappa_2)/(1-\kappa_2)]''\le0$ wherever $\kappa_2<1$. At negative $P$ the corresponding cone formula uses $|P|$ for aligned fields with $S=0$.
\end{theorem}
\begin{proof}
Positive semidefiniteness of the Hessian implies $\mathcal F\ge0$. From the normal form,
\begin{equation}
\begin{aligned}
    \LH_{SS}&=\mathcal F+O(S),\quad
    \LH_{SP}=S\mathcal F'+O(S^2),\\
    \LH_{PP}&=\tfrac12 S^2\mathcal F''+O(S^3),\\
    \det\operatorname{Hess}_{S,P}\LH
    &=\tfrac12 S^2[\mathcal F\mathcal F''
    -2(\mathcal F')^2]+O(S^3).
\end{aligned}
\label{eq:hessian_expansion}
\end{equation}
Nonnegativity for arbitrarily small nonzero $S$ forces $\mathcal F\mathcal F''-2(\mathcal F')^2\ge0$. Since $\mathcal G''=[2(\mathcal F')^2-\mathcal F\mathcal F'']/\mathcal F^3$, the first inequality follows. Equation~\eqref{eq:kappaF} with positive factors yields the second. Higher-order terms cannot cancel a negative leading coefficient.
\end{proof}

\begin{proposition}[Finite-domain sufficiency]\label{prop:suff}
Let $\mathcal G$ be smooth and positive on a neighborhood of $[0,P_h]$, with $\mathcal G''\le0$ and $\mathcal G>P$ on the sampled positive interval. If these inequalities hold on a slightly larger interval (with $\mathcal G>|P|$ also at negative $P$ near zero), then $\LH=S+S^2/(2\mathcal G(P))$ is causal in an open neighborhood of the full segment.
\end{proposition}
\begin{proof}
For this exact Lagrangian $\LH_{SS}=1/\mathcal G$ and
\begin{equation}
 \det\operatorname{Hess}_{S,P}\LH=-\frac{S^2 \mathcal G''}{2\mathcal G^3}\ge0.
\end{equation}
The Hessian is positive semidefinite throughout the specified neighborhood in $P$. At $S=0$, $\LH_S=1$ and $\LH_S-\mathcal U=1-|P|/\mathcal G>0$. By continuity the latter inequality and $\LH_S>0$ persist in an open neighborhood of the compact branch; the regular Legendre map and causal cones follow from the test in Appendix~\ref{app:causal}. At the invariant origin the aligned field magnitudes vanish, while nonzero null tensors must be treated separately: the rank-one null deformation in Appendix~\ref{app:causal} is causal for every such tensor. The construction proves sufficiency for this representative, not for arbitrary choices of $\mathcal R$.
\end{proof}

\begin{theorem}[Global optical rigidity]\label{thm:rigid}
Assume a smooth parity-invariant Maxwell-matching Lagrangian is regular and causal in an open neighborhood of each point of the branch $S=0$, $0\le P<\infty$. Then $\mathcal F\equiv0$ on this branch and both characteristic factors equal unity.
\end{theorem}
\begin{proof}
If $\mathcal F$ is positive anywhere, its positive component cannot have a finite endpoint at which $\mathcal F=0$: the positive concave function $\mathcal G$ is bounded above at any finite endpoint by a tangent line at an interior point, contradicting $\mathcal G\to+\infty$. Smoothness at $P=0$ therefore implies $\mathcal F(0)>0$, and the component extends to all positive $P$. Parity gives $\mathcal G'(0)=0$. Concavity implies $\mathcal G(P)\le \mathcal G(0)$, whereas positive causal cones require $\mathcal G(P)>P$. This is impossible for arbitrarily large $P$. Hence $\mathcal F=0$, and Eq.~\eqref{eq:kappaF} gives the result.
\end{proof}

Theorem~\ref{thm:rigid} establishes optical rigidity on an unbounded parity-invariant matching branch. Finite exterior intervals retain nonlinear freedom: $\mathcal G=a-cP^2$, with $c>0$ and $a>P_h+cP_h^2$, satisfies Proposition~\ref{prop:suff} and parity. The distinction generalizes the strong-field obstruction found for Born-type models \cite{RussoTownsend2026} to two-invariant completions with arbitrary higher-order terms. Full constitutive rigidity follows under the next, two-sided geometric hypothesis.

\begin{theorem}[Affine-line causal rigidity]\label{thm:fullrigid}
Let $\Omega\subset\mathbb R^2$ be an open convex invariant domain and $\LH\in C^2(\Omega)$. Assume $\LH_S>0$, a regular electric Legendre map and positive causal characteristic factors at every aligned non-null state in $\Omega$. Suppose $\Omega$ contains a complete affine line $X_0+t\bm\tau$ ($t\in\mathbb R$, $|\bm\tau|=1$), and that the restriction of $\LH$ to this line is bounded above by an affine function of $t$. Then throughout $\Omega$,
\begin{equation}\label{eq:affinerigidity}
\boxed{
\LH(S,P)=aS+bP+c,\qquad a>0.
}
\end{equation}
If the origin belongs to $\Omega$, Maxwell normalization $\LH_S(0,0)=1$, $\LH(0,0)=0$ fixes $a=1,c=0$; $b=0$ follows if the topological flux convention also fixes $\LH_P(0,0)=0$. In particular the original matching condition $\LH(0,P)=0$ on the complete $P$ axis gives $b=c=0$ without the extra convention.
\end{theorem}
\begin{proof}
Write $X=(S,P)$ and choose a unit normal $\bm n=(n_S,n_P)$ to $\bm\tau$. Each $X\ne0$ is realized by aligned fields with $E^2=\rho+S$, $B^2=\rho-S$, $EB=P$, where $\rho=\sqrt{S^2+P^2}$. Appendix~\ref{app:causal} implies $\operatorname{Hess}\LH\succeq0$, also at the origin by continuity if it belongs to $\Omega$. Thus $\LH$ is convex. Subtract an affine function $A(X)$ extending the affine upper bound on the line. The restriction of $\Psi=\LH-A$ to the complete line is convex and bounded above, hence constant, say $d$. The supporting-plane inequality \cite{Rockafellar1970} gives, at arbitrary $X\in\Omega$,
\begin{equation}\label{eq:lineality}
 d\ge \Psi(X)+\nabla\Psi(X)\cdot(X_0-X+t\bm\tau),\qquad t\in\mathbb R.
\end{equation}
Consequently $\partial_{\bm\tau}\Psi=0$ everywhere. Every parallel fiber through an interior point is complete: for any $X\in\Omega$, choose $\epsilon>0$ sufficiently small that $Y=X+\epsilon(X-X_0)$ lies in $\Omega$. Then for every $t$, $X+t\bm\tau$ is a convex combination of $Y$ and $X_0+[(1+\epsilon)t/\epsilon]\bm\tau$. This proves the claim by convexity. Thus $\LH=A+\lambda(\bm n\cdot X)$ with $\lambda''\ge0$ on the open projected interval; the Hessian is $\lambda''\bm n\bm n^{\mathsf T}$ and $\LH_S$ is constant along each parallel fiber.

The strong-field causal inequality in Appendix~\ref{app:causal} now reads
\begin{equation}\label{eq:affinestrong}
 \LH_S>\lambda''(\bm n\cdot X)\big[\rho+(n_P^2-n_S^2)S-2n_Sn_PP\big].
\end{equation}
Indeed the bracket equals $(-Bn_S+En_P)^2$. Along a complete fiber $X+t\bm\tau$, its ratio to $|t|$ tends, as $t\to\pm\infty$, to $1\pm\bm w\cdot\bm\tau$, where $\bm w=(n_P^2-n_S^2,-2n_Sn_P)$. These two coefficients sum to two and at least one is positive. Hence the bracket diverges at one end of each fiber. Because $\LH_S$ and $\lambda''$ are constant on that fiber, $\lambda''=0$. The projected interval is connected, so $\lambda$ is affine and Eq.~\eqref{eq:affinerigidity} follows. Conversely every law of that form has $\mM=\mA>0$ and both cones luminal; it is causal on any such domain. This proves the asserted rigidity and its converse within the regular class.
\end{proof}

The supporting-plane argument is a standard consequence of convexity \cite{Rockafellar1970}, which also enters the derivation of NLED energy conditions \cite{RussoTownsend2024}. Here the decisive additional step is the divergence of the aligned-field Hessian contraction along complete fibers. The theorem applies even to proper open convex strips. Consequently a nonaffine regular causal law on such a domain cannot have equal finite asymptotic slopes at both ends of any complete line: convexity would make the restriction affine. Born--Infeld has a restricted real invariant domain, while nontrivial ModMax \cite{Bandos2020} is not differentiable at the invariant origin and does not match Maxwell on $S=0$.

For comparison, parity cannot simply be dropped from Theorem~\ref{thm:rigid} on a one-sided open tube: take $\mathcal G(P)=a+bP$ with $a>0$ and $b\ge1$. On $P\ge0$, $\mathcal G>P$, $\mathcal G''=0$, and the representative $\LH=S+S^2/(2\mathcal G)$ is causal in a (not necessarily uniform-width) open neighborhood of each point of the positive half-line by Proposition~\ref{prop:suff}. Its $\mathcal F=1/\mathcal G$ is positive. It is not a full-plane causal completion. In fact, a single matching half-line does not force complete constitutive rigidity even for globally smooth, causal Lagrangians. To see this, put $\rho=\sqrt{S^2+P^2}$, $\zeta=\rho-P\ge0$, and choose a fixed positive invariant scale $a$. Set
\begin{equation}
 h(\zeta)=\int_0^\zeta \exp(-a/t)\,\dd t,\qquad \LH=S+\eta h(\rho-P),\qquad 0<\eta<\frac{1}{3+4/e}.
\end{equation}
Extend $h$ smoothly by zero for $\zeta\le0$. It is convex and nondecreasing, with $0\le h'\le1$ and $0\le \zeta h''\le1/e$. The function $\zeta$ is convex; its composition with $h$ is smooth away from the origin and also there by flatness of $h$ (each derivative of $\zeta$ away from zero grows at most as a power of $1/\rho$, whereas derivatives of $h$ decay faster than any such power). Thus the correction is convex and smooth on the full plane, and its first jet vanishes on the positive $P$-axis. For $\rho>0$, $|\zeta_S|\le1$, $|\nabla \zeta|^2=2\zeta/\rho$, and $0\preceq \operatorname{Hess}\zeta\preceq\mathsf I/\rho$. Therefore for the vector $\bm v=(-B,E)$, whose squared norm is $2\rho$,
\begin{align}
 \LH_S&\ge1-\eta,\\
 \mathcal U=\bm v^{\mathsf T}(\operatorname{Hess}\LH)\bm v&\le\eta(2h'+4\zeta h'')\le\eta(2+4/e).
\end{align}

The bound on $\eta$ gives $\LH_S-\mathcal U>0$ for every aligned non-null background, hence regular causal cones by Appendix~\ref{app:causal}. At the origin the correction is flat, including for the linearization about nonzero null fields. The law differs from Maxwell wherever $\zeta>0$ but coincides with it to every order along the positive half-line. Completeness of the affine line in Theorem~\ref{thm:fullrigid} is therefore essential.

Conversely, constitutive nontriviality is weaker than optical nontriviality even on finite domains. For $\LH=S+\alpha S^4$ with $\alpha>0$, the Hessian is $\operatorname{diag}(12\alpha S^2,0)$, $\LH_S=1+4\alpha S^3$, and $\LH_S-\mathcal U=1+4\alpha S^3-12\alpha S^2 B^2$. The latter two equal one on $S=0$ and remain positive in a sufficiently small neighborhood of any compact segment. Thus the theory is causal there, but $\mathcal F=0$, both cones are Maxwell's and the quadratic bulk action is unchanged. This counterexample is not globally causal.

On an open matching interval the exact profile criterion is either $\mathcal F\equiv0$, or $\mathcal F>0$ with smooth $\mathcal G=1/\mathcal F$, $\mathcal G''\le0$ and $\mathcal G>|P|$. The positive-component argument excludes a finite zero adjacent to a positive component, and Proposition~\ref{prop:suff} supplies local sufficiency at each point. On a closed matching segment the conditions are necessary there and sufficient when they admit a smooth extension to a larger interval. Necessity of such an extension would require information beyond the matching endpoints.

\section{Thermodynamic criticality}\label{sec:critical}

The Rayleigh interval links characteristic propagation to a thermodynamic observable: the temperature at an ordinary isothermal critical point. The equation of state obtained from Eq.~\eqref{eq:hawkingtemp} is
\begin{equation}\label{eq:eos}
\PL=\frac{T}{2\GN r}-\frac{1}{8\pi\GN r^2}
+\HH(Q_e/r^2,Q_m/r^2).
\end{equation}
For a $C^2$ Hamiltonian, variation of $r$ at fixed charges gives
\begin{equation}\label{eq:radial}
\frac{\dd}{\dd r}\HH(Q_e/r^2,Q_m/r^2)=-\frac{2K}{r},\qquad \frac{\dd K}{\dd r}=-\frac{2(K+J)}r,
\end{equation}
with matter couplings held fixed. Assume $\HH\in C^3$ for cubic nondegeneracy. Since $V=4\pi r^3/3$ is strictly increasing, the simultaneous first and second derivative conditions in $r$ are equivalent to those in $V$. At fixed $T,\Qv$ the first derivative is $-T/(2\GN r^2)+1/(4\pi\GN r^3)-2K/r$, and the second is $T/(\GN r^3)-3/(4\pi\GN r^4)+(6K+4J)/r^2$. Setting both to zero and eliminating $T$ gives
\begin{equation}\label{eq:crit}
K_c+2J_c=\frac{1}{8\pi\GN r_c^2},\qquad
\pi r_cT_c=\frac{J_c}{K_c+2J_c}.
\end{equation}
We consider candidate isothermal inflection points with positive $r_c,T_c,P_{\Lambda,c}$ and an admissible outer horizon. The cubic isothermal derivative must be nonzero; in addition the inferred pressure $P_{\Lambda,c}=\HH_c+2J_c-K_c$ must be positive. Such local criticality is not by itself a proof of phase coexistence: the latter requires globally competing equilibria and an appropriate ensemble \cite{HawkingPage1983,Chamblin1999b,Tavakoli2022,TavakoliErratum2023}.

\begin{corollary}[General Pleba\'nski critical optical interval]\label{cor:generalcrit}
At an ordinary positive-temperature isothermal inflection point with $K_c>0$ and $\LH_S>0$, provided the electric Legendre chart is regular and both transverse characteristic roots are real and strictly positive, one has
\begin{equation}\label{eq:critgeneric}
\boxed{\frac{\kappa_{\mathrm{min},c}}{1+2\kappa_{\mathrm{min},c}}
\le \pi r_cT_c \le
\frac{\kappa_{\mathrm{max},c}}{1+2\kappa_{\mathrm{max},c}}.}
\end{equation}
Apply Eq.~\eqref{eq:rayleigh} to $J_c/K_c$ in Eq.~\eqref{eq:crit}, using the monotonicity of $x/(1+2x)$ for $x>0$. The result holds for every theory satisfying the stated local hypotheses.
\end{corollary}

If both modes are causal, $0<\pi r_c T_c\le1/3$. Equality holds if and only if $\mM_c\hv_c=\mA_c\hv_c$, since the positive semidefinite matrix $\mA_c-\mM_c$ has zero quadratic form on $\hv_c$ precisely when it annihilates that vector. This identifies a luminal flux eigenmode but does not fix the complementary mode. In the equal-charge Maxwell-matching family the critical point reduces to the standard RN--AdS result \cite{KubiznakMann2012}. For $Q_e=Q_m=Q$,
\begin{equation}
 r_c^2=48\pi\GN Q^2,\quad T_c=\frac1{3\pi r_c},\quad P_{\Lambda,c}=\frac1{16\pi\GN r_c^2}.
\end{equation}

The third isothermal derivative is $-1/(2\pi\GN r_c^5)$, so the local critical point is cubic. The polynomial representative $\mathcal F=\lambda$ with $\lambda=(1-\kappa_*)r_c^4/[(1+\kappa_*)Q^2]$ realizes any $\kappa_*\in(0,1)$ at this horizon and remains causal on the exterior background. Proposition~\ref{prop:suff} provides an open-neighborhood causal completion on the finite exterior field interval, since constant $\mathcal G$ is admissible. Thus the Maxwell value of the critical temperature is compatible with an arbitrarily small positive transverse speed of the second polarization. By Theorem~\ref{thm:rigid}, such parity-invariant completions cannot remain causal in an open neighborhood of the entire unbounded matching branch.

Born--Infeld electrodynamics provides a check outside the Maxwell-matching subclass. For $\beta>0$ its aligned Hamiltonian is $\HH=\beta^2(\sqrt{1+z}-1)$, $z=|\hv|^2/\beta^2$. Differentiation gives $\bm p=\hv/\sqrt{1+z}$, with Hessian eigenvalues $(1+z)^{-3/2}$ along the flux and $(1+z)^{-1/2}$ orthogonally. Equation~\eqref{eq:Afromjet} gives the corresponding eigenvalues $(1+z)^{-1/2}$ and $(1+z)^{1/2}$ of $\mA$. Hence $\mM=\mA/(1+z)$, recovering the coincident Born--Infeld cones \cite{BornInfeld1934,Mezincescu2024}. Whenever an admissible ordinary critical point exists, its temperature obeys the exact relation $\pi r_cT_c=1/(3+z_c)$. For Born--Infeld criticality see~\cite{Gunasekaran2012BI,Wang2019Extended}, and for the causal geometry of its characteristic cone see~\cite{GibbonsHerdeiro2001}.

\section{Optical trapping and sharp causal bounds}\label{sec:trapping}
The two Fresnel factors in an aligned non-null electromagnetic field have the form $-\omega^2+k_\parallel^2+\kappa_i k_\perp^2$ by boost and axial symmetry (Appendix~\ref{app:genericoptics}). In the static exterior the corresponding covariant metrics, up to conformal factors, are
\begin{equation}
 \dd s_i^2=-f\dd t^2+\frac{\dd r^2}{f}+\frac{r^2}{\kappa_i}\dd\Omega^2.
\end{equation}
The optical metric is regular at the nonextremal future horizon in ingoing coordinates $v=t+\int \dd r/f$, where its radial part is $-f\dd v^2+2\dd v\dd r$ and $\kappa_i(r_h)>0$. The equatorial null Hamiltonian constraint is $-p_t^2/f+fp_r^2+\kappa_i p_\phi^2/r^2=0$. Writing $\mathcal E=-p_t$, $L_z=p_\phi$, $b=L_z/\mathcal E$, one obtains
\begin{equation}\label{eq:potential}
 \dot r^2=\mathcal E^2-L_z^2 U_i(r),\quad U_i=\kappa_i W,\quad W=f/r^2.
\end{equation}
Here primes on radial potentials denote derivatives with respect to $r$. Circular rays satisfy $U_i'=0$ and $b^2=1/U_i$; their radial linearized equation is $\delta\ddot r=-(L_z^2/2)U_i''\delta r$. Thus nondegenerate minima are stable and maxima unstable within geometric optics. Multiple photon spheres, including stable ones, are known in nonlinear electromagnetic black-hole models \cite{Liu2020,Guo2023,MurkSoranidis2024}. The following construction establishes their unbounded finite multiplicity through constitutive freedom alone.

\begin{theorem}[Unbounded finite trapping multiplicity on the background]\label{thm:trapping}
Fix a nonextremal RN--AdS equal-charge exterior with $Q\ne0$. For any positive integer $N$ and any compact radial interval with nonempty interior strictly outside the horizon, a smooth on-background causal constitutive law exists that agrees with Maxwell near the horizon and infinity, and introduces at least $N$ nondegenerate stable and $N$ unstable circular rays within the chosen interval in its second polarization.
\end{theorem}
\begin{proof}
Choose a smooth cutoff $0\le\chi\le1$ supported inside the interval and equal to one on an inner subinterval. Choose $a>0$ with $3a<\min_{\operatorname{supp}\chi}W$ and set $U_2=(1-\chi)W+a\chi[2+\cos(k_N(r-r_0))]$, so $0<U_2\le W$ in the exterior and $\kappa_2=U_2/W$ is smooth, equals one off the support, and obeys Eq.~\eqref{eq:kappaF}. Choose $k_N$ and phase $r_0$ so that at least $N$ maxima and $N$ minima lie strictly inside the subinterval with $\chi=1$. There $U_2'=-ak_N\sin(k_N(r-r_0))$ and $U_2''=-ak_N^2\cos(k_N(r-r_0))$, yielding nondegenerate extrema. The invertible map $r\mapsto P=Q^2/r^4$ transfers the profile to Eq.~\eqref{eq:inverseF}; compact support away from the horizon and infinity gives smooth matching at both endpoints. Parameters are fixed once for the chosen geometry; the law has no explicit coordinate dependence. The result is a lower bound on multiplicity, not an exact count.
\end{proof}

Theorem~\ref{thm:concavity} excludes a nonzero compactly supported $\mathcal F$ on a connected branch with open-neighborhood causality, since its reciprocal would diverge at a finite endpoint of a positive component. The trapping construction therefore belongs to the on-background causal class.

\begin{corollary}[Exclusion of inner circular rays]\label{cor:inner}
For an optically nontrivial completion ($\mathcal F\not\equiv0$) causal on an open neighborhood of a connected finite segment from the Maxwell limit, all circular rays of the second polarization lie strictly outside the ordinary outer RN--AdS photon sphere.
\end{corollary}
\begin{proof}
The positive component argument ensures $\mathcal F>0$ throughout the segment. The tangent-line inequality for $\mathcal G$ gives $\mathcal G-P\mathcal G'\ge \mathcal G(0)>0$. Thus $\dd\kappa_2/\dd P=2(P\mathcal G'-\mathcal G)/(\mathcal G+P)^2<0$. Since $\dd P/\dd r=-4P/r$, $\dd\kappa_2/\dd r>0$. In the RN--AdS exterior, $W'=(-2r^2+6\GN Mr-32\pi\GN Q^2)/r^5$ is positive between the outer horizon and its largest positive root $r_{\rm ph,1}$: it is positive at a nonextremal outer horizon and the numerator is a downward quadratic. Wherever $W'\ge0$, $U_2'=\kappa_2 W'+W\dd\kappa_2/\dd r>0$. This excludes all circular rays up to and including $r_{\rm ph,1}$.
\end{proof}

\begin{theorem}[Unique exterior photon sphere under nonincreasing reciprocal curvature]\label{thm:uniqueph}
Let the equal-charge RN--AdS exterior be regular and nonextremal, and let a smooth, optically nontrivial Maxwell-matching completion be causal on an open field neighborhood of $[0,P_h]$. Suppose $\mathcal G'(0)\le0$ (in particular, parity invariance suffices). Then the modified polarization has exactly one exterior circular ray radius, a nondegenerate maximum of $U_2$ strictly outside $r_{\rm ph,1}$.
\end{theorem}
\begin{proof}
The positive-component argument and concavity yield $\mathcal G>P$ and $\mathcal G''\le0$; the initial-slope hypothesis then gives $\mathcal G'\le0$. Write $m=\GN M$, $q_g^2=8\pi\GN Q^2$, and $W=\ell^{-2}+r^{-2}-2m/r^3+q_g^2/r^4$. For $r>r_{\rm ph,1}$, $W'<0$. The equation $U_2'=0$ is equivalent to
\begin{equation}\label{eq:crossing}
 2r^2-6mr+4q_g^2=8Q^2 W(r)\frac{\mathcal G-P\mathcal G'}{\mathcal G^2-P^2}.
\end{equation}
Indeed $r\,\partial_r\log\kappa_2=8P(\mathcal G-P\mathcal G')/(\mathcal G^2-P^2)$ and $Pr^4=Q^2$. The left side is zero at $r_{\rm ph,1}$, strictly increasing thereafter (the outer root is the larger root of the quadratic), and tends to infinity. The right side is positive and strictly decreasing: $W$ strictly decreases, $\mathcal G$ is nondecreasing as $r$ increases, $P$ strictly decreases, $\mathcal G^2-P^2$ strictly increases, and $\mathcal G-P\mathcal G'$ is nondecreasing in $P$ since its derivative is $-P\mathcal G''\ge0$. It has a finite limit at infinity since $\mathcal G(0)>0$. The unique crossing is transverse. More explicitly $U_2'=\kappa_2 r^{-5}$ times the right side minus the left side of Eq.~\eqref{eq:crossing}, so $U_2''<0$ there. Corollary~\ref{cor:inner} excludes every remaining exterior radius.
\end{proof}

Parity provides a sufficient condition for $\mathcal G'(0)\le0$. The essential optical restriction is nonincreasing reciprocal curvature; the following exact family shows what becomes possible when the slope is positive.

\begin{figure}[t]
\centering
\includegraphics[width=0.96\linewidth]{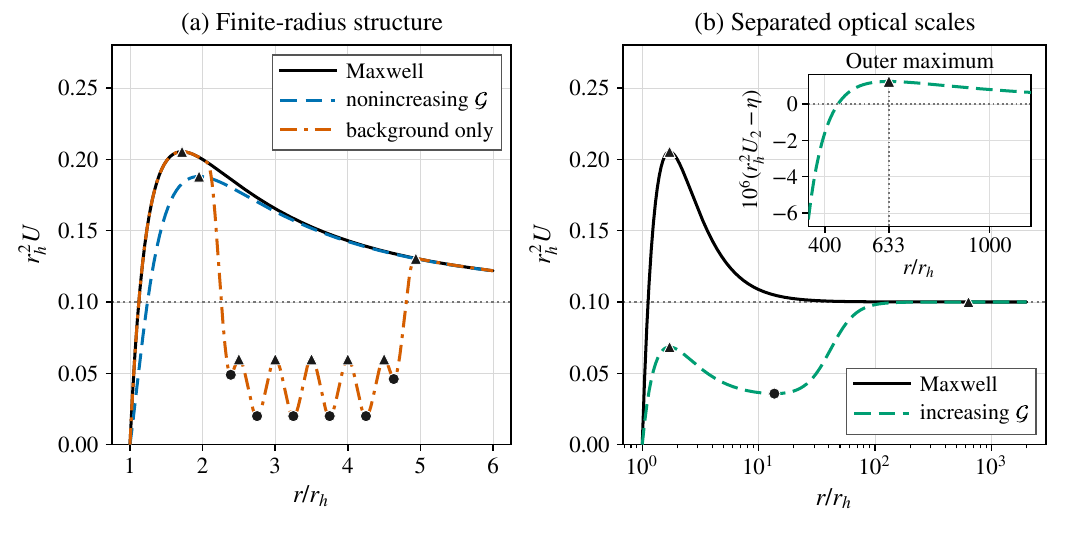}
\caption{Exact optical potentials on a fixed RN--AdS exterior with $\eta=0.1$, $\nu=0.2$, $\mu=0.65$ (the horizon relation is $2\mu=1+\eta+\nu$). Triangles and circles mark nondegenerate maxima and minima. (a) Maxwell, constant $\mathcal G/P_h=2$, and the background-only cutoff construction with $a r_h^2=0.02$, inner interval $[2.5,4.5]r_h$, and $k_Nr_h=4\pi$; the cutoff is supported in $[2,5]r_h$. The inner interval contains four full oscillations; transition roots are located numerically, without a completeness assertion. (b) The affine profile $\mathcal G/P_h=10^{-6}+2P/P_h$ on a logarithmic radial axis, exhibiting the three distinct scales. The inset resolves the distant maximum at $r/r_h\simeq633.430975388$ using $10^6(r_h^2U_2-\eta)$ rather than the full potential. Dotted horizontal lines denote the boundary potential $\eta$.}\label{fig:trapping}
\end{figure}

\begin{theorem}[Causal optical multitrapping with increasing reciprocal curvature]\label{thm:multicausal}
For every nonextremal equal-charge RN--AdS exterior with $Q\ne0$ and finite $\ell$, and each fixed $\sigma>1$, the family $\mathcal G(P)=P_h\varepsilon+\sigma P$ with sufficiently small finite $\varepsilon>0$ has a regular causal completion on an open field neighborhood of the entire exterior segment. It supports at least three distinct nondegenerate exterior circular rays in the modified polarization, with the respective maximum--minimum--maximum ordering and the scales in Eq.~\eqref{eq:nonparityscales}. The metric and restricted thermodynamic branch are independent of $\varepsilon$ and $\sigma$.
\end{theorem}
\begin{proof}[Proof]
Fix such a geometry. Take $\mathcal G(P)=P_h\varepsilon+\sigma P$, where $\sigma>1$ and $\varepsilon>0$ are fixed constitutive parameters once chosen. This profile has $\mathcal G''=0$, $\mathcal G>P$ on $[0,P_h]$ and a causal open-neighborhood representative by Proposition~\ref{prop:suff}; it is not parity invariant. Introduce $x=r/r_h$, $\eta=r_h^2/\ell^2>0$, $\mu=m/r_h$, $\nu=q_g^2/r_h^2$, and $w(x)=r_h^2W(r_h x)=\eta+x^{-2}-2\mu x^{-3}+\nu x^{-4}$. The sign of $U_2'$ is the sign of the difference between the right and left sides of Eq.~\eqref{eq:crossing}, equivalently of
\begin{equation}\label{eq:nonparitydifference}
 \mathcal D_\varepsilon(x)=\frac{8w(x)\varepsilon}{[\varepsilon+(\sigma-1)x^{-4}][\varepsilon+(\sigma+1)x^{-4}]}-(2x^2-6\mu x+4\nu).
\end{equation}
On compact positive $x$ intervals, $\mathcal D_\varepsilon$ converges in $C^1$ to the negative of the quadratic as $\varepsilon\to0^+$. Its larger root $x_1=r_{\rm ph,1}/r_h>1$ is simple with negative derivative in this limiting difference. There is therefore a nearby simple maximum of $U_2$ for all sufficiently small positive $\varepsilon$.

The exact rational expression resolves two further radial scales. Uniformly in $C^1$ on compact intervals of $y>0$,
\begin{equation}
\begin{aligned}
    \varepsilon^{1/3}\mathcal D_\varepsilon(\varepsilon^{-1/6}y)
    &\longrightarrow \frac{8\eta y^8}{\sigma^2-1}-2y^2,\\
    \varepsilon\mathcal D_\varepsilon(\varepsilon^{-1/2}y)
    &\longrightarrow 8\eta-2y^2.
\end{aligned}
\label{eq:nonparityscales}
\end{equation}
The first limit has a positive simple root $y_m=[(\sigma^2-1)/(4\eta)]^{1/6}$ with derivative $12y_m>0$; the second has a positive simple root $y_o=2\sqrt\eta$ with derivative $-4y_o<0$. By $C^1$ convergence and the intermediate value theorem, each root persists in its own rescaled neighborhood, with the same derivative sign. Consequently, for all sufficiently small $\varepsilon>0$, there are at least three distinct nondegenerate exterior circular radii: an unstable one tending to $r_{\rm ph,1}$, a stable one with $r/r_h\sim y_m\varepsilon^{-1/6}$, and another unstable one with $r/r_h\sim y_o\varepsilon^{-1/2}$. These asymptotic relations establish the existence and separation of exact roots for finite parameters, not an approximate metric or an exact count of all roots. The causal neighborhood may shrink as $\varepsilon\to0$; no uniformly causal limiting law is claimed. The representative $\LH=S+S^2/(2\mathcal G)$ has the Maxwell first jet on $S=0$ for all these parameters. Hence its gravitational source and fluxes are identical on the equal-charge ray; at fixed mass integration constant the geometry, and at fixed couplings the restricted equilibrium functions, are unchanged.
\end{proof}
Theorem~\ref{thm:multicausal} isolates the constitutive freedom behind multitrapping; it does not extend the statement to arbitrary NLED backgrounds \cite{MurkSoranidis2024,GoulartPhoton2024,Guo2023}. Figure~\ref{fig:trapping} illustrates both causal classes on one exterior. For the rational example, isolation of the real roots of the numerator of the exact derivative gives three exterior roots at $r/r_h=1.717055046,13.636501727,633.430975388$ for $\varepsilon=10^{-6}$. Their dimensionless second derivatives have signs $-,+,-$, respectively. The general theorem asserts at least three exterior roots.

\subsection{Capture thresholds and physical angles}\label{sec:capture}
For the smooth Maxwell limit, $U_i\to\ell^{-2}$ at infinity. In the RN--AdS case $W=\ell^{-2}+r^{-2}+O(r^{-3})$. A regular $\mathcal F$ gives $\kappa_2=1+O(r^{-4})$, so $U_2$ also approaches $\ell^{-2}$ from above. Both potentials vanish at the horizon and attain a global maximum $U_{i,*}>\ell^{-2}$ at finite radius. Inward rays admitted from the boundary have $b^2<\ell^2$. Excluding separatrices, capture occurs for $b^2<1/U_{i,*}$ and a return to the boundary occurs for $1/U_{i,*}<b^2<\ell^2$ whenever the outer turning point is simple. The critical parameters are therefore
\begin{equation}
 b_{i,*}=U_{i,*}^{-1/2},\qquad b_{2,*}\ge b_{1,*}.
\end{equation}
The inequality follows from $U_2\le U_1$, not from a comparison of arbitrary circular orbits. For an optically nontrivial open-neighborhood causal completion, $\mathcal F>0$ at every finite exterior radius by the positive-component argument. Since $U_2$ attains its maximum at a finite radius, $U_{2,*}<U_{1,*}$ and hence $b_{2,*}>b_{1,*}$, even without parity. The lower bound is strict for every nontrivial profile. Its sharpness at fixed horizon factor is proved in Corollary~\ref{cor:sharpnomono}. Polarization-dependent shadows are already known in NLED \cite{DePaula2026}; we focus on exact nonuniqueness of the capture and returning-ray data.

\begin{theorem}[Sharp exterior and capture bounds at fixed horizon factor]\label{thm:sharp}
Under the hypotheses of Theorem~\ref{thm:uniqueph}, fix $\kappa_h=\kappa_2(r_h)\in(0,1)$ and define
\begin{equation}
 z_h=\frac{1-\kappa_h}{1+\kappa_h},\quad a=z_h r_h^4,\quad
 K_a(r)=\frac{r^4-a}{r^4+a}.
\end{equation}
Then for $r\ge r_h$,
\begin{equation}\label{eq:sharp-profile}
 \kappa_2(r)\ge K_a(r),
\end{equation}
with equality throughout the exterior for the constant reciprocal curvature $\mathcal G(P)=\mathcal G_h=P_h/z_h$. At any fixed $r>r_h$ the horizon-factor-independent infimum is
\begin{equation}\label{eq:universal-profile}
 \kappa_2(r)>\frac{r^4-r_h^4}{r^4+r_h^4};
\end{equation}
it is not attained by a theory with nondegenerate cones at the horizon. Let $r_a$ be the unique maximum radius of $W K_a$, and $r_1=r_{\rm ph,1}$. The sharp capture bound is
\begin{align}\label{eq:sharp-capture}
 1<\frac{b_{2,*}}{b_{1,*}}
 &\le\left[\frac{W(r_1)}{W(r_a) K_a(r_a)}\right]^{1/2}\\
 &<\left[\frac{1+z_h(r_h/r_1)^4}
 {1-z_h(r_h/r_1)^4}\right]^{1/2}.\nonumber
\end{align}
The middle bound is attained precisely by the constant $\mathcal G$ profile (without fixing higher normal jets). Its radius is characterized exactly by the unique root $r_a>r_1$ of
\begin{align}\label{eq:optimal-radius}
 (2r_a^2-6mr_a+4q_g^2)(r_a^8-a^2)
 =8a r_a^8 W(r_a),
\end{align}
where $m=\GN M$ and $q_g^2=8\pi\GN Q^2$.
\end{theorem}
\begin{proof}
The initial-slope condition $\mathcal G'(0)\le0$ and concavity imply $\mathcal G'\le0$ on $[0,P_h]$. Thus $\mathcal G(P)\ge \mathcal G_h>P_h$ for $0\le P\le P_h$. It follows that
\begin{equation}
 0\le P\mathcal F(P)=\frac{P}{\mathcal G(P)}\le\frac{P}{\mathcal G_h}=z_h(r_h/r)^4.
\end{equation}
The map $z\mapsto(1-z)/(1+z)$ is strictly decreasing, proving Eq.~\eqref{eq:sharp-profile}. Constant $\mathcal G=\mathcal G_h$ satisfies Proposition~\ref{prop:suff}, since $\mathcal G_h>P_h$, and realizes equality. Letting $z_h$ increase to one within these constant profiles proves the claimed infimum and the strict inequality at every exterior radius. The limiting horizon cone is degenerate and excluded.

The pointwise inequality gives $\max(W\kappa_2)\ge\max(WK_a)$, hence the upper bound in Eq.~\eqref{eq:sharp-capture}. Both profiles have a finite maximum; Theorem~\ref{thm:uniqueph} applies to the constant representative. The maximum radius $r_a$ is strictly greater than $r_1$, so $W(r_a)K_a(r_a)>W(r_1)K_a(r_1)$. This proves the strict improvement over the bound evaluated at $r_1$. Equation~\eqref{eq:optimal-radius} follows from $W' K_a+W K_a'=0$ using $K_a'/K_a=8ar^3/(r^8-a^2)$.

If equality holds in the sharp capture bound, then $W(r_a)\kappa_2(r_a)=W(r_a)K_a(r_a)$, since this value cannot exceed the common maximum. Consequently $\mathcal G(P_a)=\mathcal G_h$ at $P_a=Q^2/r_a^4\in(0,P_h)$. Monotonicity makes $\mathcal G$ constant on $[P_a,P_h]$. Concavity implies $\mathcal G'\ge0$ on $[0,P_a]$, and the nonincreasing assumption gives $\mathcal G'\le0$ there; hence $\mathcal G'=0$ throughout. Conversely constant $\mathcal G$ realizes the bound. The strict lower inequality follows from the preceding capture argument.
\end{proof}

The constant-$\mathcal G$ representative extremizes exterior slowdown and capture at fixed horizon factor. In the nonincreasing class Eq.~\eqref{eq:universal-profile} implies, in particular, $v_{\perp,2}/c>\sqrt{15/17}\simeq0.9393$ at $r=2r_h$, independently of the positive horizon factor.

\begin{figure}[t]
\centering
\includegraphics[width=0.96\linewidth]{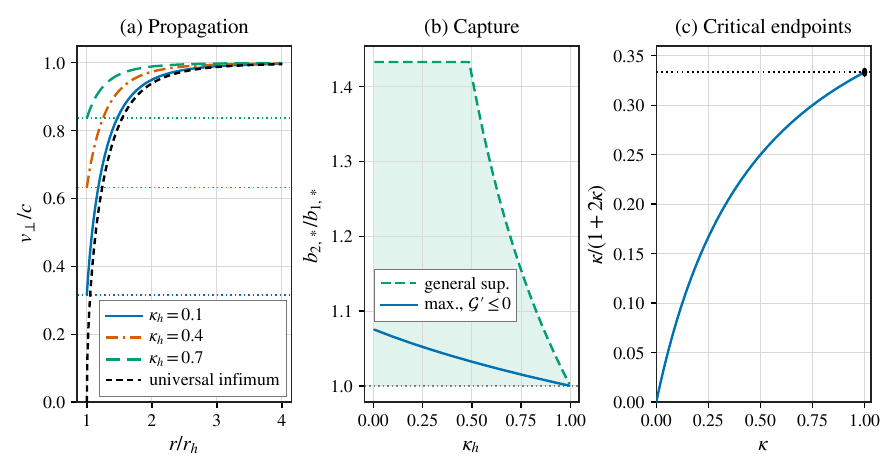}
\caption{(a) The three colored curves are the attained lower speed profiles $\sqrt{K_a}$ at fixed horizon factor, and colored dotted lines are the corresponding unattained exterior infima $\sqrt{\kappa_h}$ without the nonincreasing condition. The dashed black curve is the horizon-factor-independent infimum in the nonincreasing class; the horizon itself is excluded from this limiting profile. (b) Upper capture bounds for the geometry in Fig.~\ref{fig:trapping}. Solid: attained maximum under $\mathcal G'\le0$; dashed: nonattained general supremum. The shaded region between one and the supremum is a necessary bound. (c) The increasing critical endpoint function $\kappa/(1+2\kappa)$; the minimum and maximum factors select the endpoints of the allowed temperature interval. The dotted line is the causal Maxwell ceiling $1/3$.}\label{fig:bounds}
\end{figure}

\begin{corollary}[Sharp capture bounds without the nonincreasing-curvature condition]\label{cor:sharpnomono}
Retain open-neighborhood causality and fix $0<\kappa_h<1$, without assuming $\mathcal G'(0)\le0$. Then $\kappa_2(r)>\kappa_h$ for every $r>r_h$, with infimum $\kappa_h$ at fixed finite radius. Writing $W_*=W(r_1)$ and $u_0=\ell^{-2}$, the capture ratio has infimum $1$ and supremum $[W_*/\max\{\kappa_hW_*,u_0\}]^{1/2}$; neither is attained.
\end{corollary}
\begin{proof}[Proof]
The strict radial increase of $\kappa_2$ established in the proof of Corollary~\ref{cor:inner} gives $\kappa_2(r)>\kappa_h$ for every $r>r_h$. This weaker bound is optimal: in the exact non-parity-invariant family above, choose $\sigma=z_h^{-1}-\varepsilon>1$. Then $\mathcal G(P_h)=P_h/z_h$ and $\kappa_2(r)\to\kappa_h$ as $\varepsilon\to0^+$ at every fixed finite $r$. In particular, at any fixed exterior radius, taking $\kappa_h\to0^+$ gives zero infimum for the transverse speed if no monotonicity is imposed. The universal bound in Eq.~\eqref{eq:universal-profile} therefore genuinely needs an additional restriction.

The sharp capture inequality in this larger class is
\begin{equation}\label{eq:nonparitycapture}
 1<\frac{b_{2,*}}{b_{1,*}}<\sqrt{\frac{W_*}{\max\{\kappa_h W_*,u_0\}}}.
\end{equation}
Indeed, $U_2(r_1)>\kappa_h W_*$ and $\max U_2>u_0$ by the Maxwell asymptotics. For the same family with $\sigma=z_h^{-1}-\varepsilon$, $\kappa_2\to\kappa_h$ uniformly on every compact radial interval $[r_h,R]$; beyond $R$, $U_2\le W\le u_0+\delta$ for sufficiently large $R$. Consequently $\limsup_{\varepsilon\to0^+}\max U_2\le\max\{\kappa_h W_*,u_0+\delta\}$ for every $\delta>0$. The reverse lower bound follows from the two strict inequalities just established. Thus the upper capture bound is a supremum, not a maximum, and it is approached by this family with the fixed horizon factor. The lower bound is also optimal at fixed $\kappa_h$, even in the parity-invariant nonincreasing subclass. For each finite $A>0$, choose
\begin{equation}\label{eq:captureinf}
 \mathcal G_A(P)=\mathcal G_h+A[1-(P/P_h)^2],\qquad \mathcal G_h=P_h/z_h.
\end{equation}
This even concave profile has $\mathcal G_A\ge \mathcal G_h>P_h$ on $[0,P_h]$ and extends causally to a neighborhood by Proposition~\ref{prop:suff}. The factor at the horizon is fixed, while $\mathcal G_A(P)\to\infty$ for each $0\le P<P_h$ as $A\to\infty$. In particular $\kappa_2(r_1)\to1$, and $W_*\kappa_2(r_1)\le U_{2,*}\le W_*$. Thus $U_{2,*}\to W_*$ and the capture ratio tends to one. Strictness for every finite admissible profile proves nonattainment. The neighborhood is not required to be uniform in $A$.
\end{proof}
Figure~\ref{fig:bounds} compares the exact bounds. The shaded region is an outer bound on the capture ratios, not a claim that every point has been realized.

For a static physical observer at radius $r_o$, the ray direction is defined by the group tangent relative to a gravitational orthonormal tetrad. Its angle $\alpha_i$ with the inward or outward radial direction (taking the acute angle) satisfies
\begin{equation}\label{eq:angle}
 \tan\alpha_i=\frac{|b|\kappa_i(r_o)\sqrt{f(r_o)}}{r_o\sqrt{1-b^2 U_i(r_o)}}.
\end{equation}
In general, this angle differs from that of the wave normal, whose tangent lacks the factor $\kappa_i$, reflecting the distinction between phase and group propagation in nonlinear electrodynamics \cite{Cruz2025}. At a turning point, Eq.~\eqref{eq:angle} is understood by continuity. For an observer exterior to a relevant capture barrier, the critical angle is obtained by setting $b=b_{i,*}$, provided the critical ray is accessible from that observer. In the asymptotic Maxwell limit, the boundary angular relation reduces to $\sin\alpha_i=|b|/\ell$ and differs from the shadow-radius relation in asymptotically flat spacetimes.

\section{Boundary optical identifiability}\label{sec:boundary}

Boundary rays probe the optical potential along their accessible trajectories. The following results distinguish exact invisibility beneath a barrier from recovery on an accessible monotone branch.

\begin{theorem}[Boundary geometric-optics invisibility]\label{thm:invisibility}
Fix an optical potential $U_0$ of the second polarization in the Maxwell-matching class, with maximum $U_{0,*}$ at some radius $r_*$ strictly outside the horizon. Suppose a second admissible profile agrees with $U_0$ for $r\ge r_*$ and differs only in a compact subset $I_{\rm hid}\subset(r_h,r_*)$ on which its potential stays strictly below $U_{0,*}$. Then its critical capture parameter and the travel-time and angular-deflection data of all noncritical, simply turning boundary-to-boundary rays agree with those of $U_0$.
\end{theorem}
\begin{proof}

The support and height conditions preserve the global maximum. For $\ell^{-2}<1/b^2<U_{0,*}$, continuity gives a turning point beyond $r_*$. The outermost turning point and the entire traversed radial interval are common to both profiles, so Hamilton's equations yield identical angular and temporal integrals for simple, noncritical returns. Rays with $1/b^2>U_{0,*}$ cross the horizon without turning. The first polarization is unchanged throughout. An exterior observer beyond the support and capture barrier also measures the same accessible critical angle by Eq.~\eqref{eq:angle}.
\end{proof}

For the on-background causal class, take $U_0=W$ and place the construction of Theorem~\ref{thm:trapping} inside the ordinary outer photon sphere. Both polarizations then share the capture threshold and returning-ray data despite the additional trapping structure of the second mode. In contrast to inverse reconstruction of the gravitational metric from boundary geodesics \cite{Hammersley2006}, the hidden quantity here is an independent optical metric on a fixed gravitational background. The equivalence concerns ray data.

\begin{figure}[t]
\centering
\includegraphics[width=0.96\linewidth]{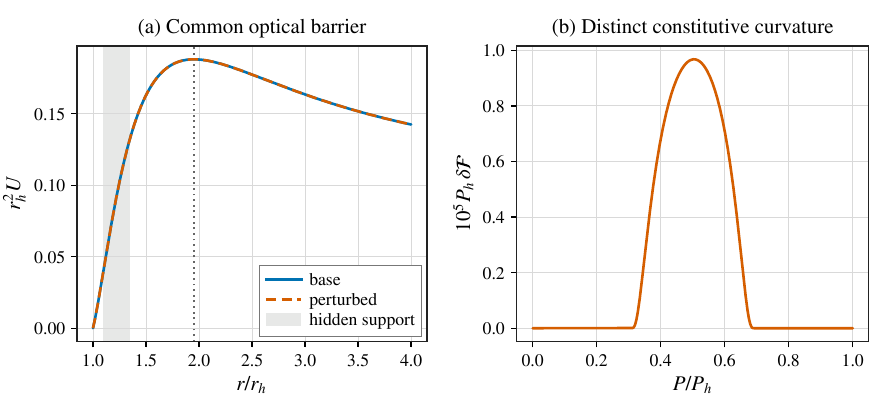}
\caption{An explicit pair realizing boundary invisibility on the geometry of Fig.~\ref{fig:trapping}. Put $p=P/P_h$, $\mathcal G_0/P_h=2-0.2p^2$, and $\mathcal G_1/P_h=\mathcal G_0/P_h-10^{-4}\beta((|p|-0.5)/0.2)$ with $\beta(t)=e^{-1/(1-t^2)}$ for $|t|<1$ and zero otherwise. The perturbation of the second derivative with respect to $p$ is bounded by $0.077<0.4$, preserving strict concavity. Both profiles satisfy $\mathcal G>|P|$ on a neighborhood of the sampled interval. (a) Identical global barrier at $r/r_h\simeq1.952012$, with hidden support shaded; (b) distinct normal curvatures. Twelve return-time quadratures on the common outer branch agree at the numerical tolerance $10^{-9}$ (dimensionless); equality itself follows exactly from Theorem~\ref{thm:invisibility}.}\label{fig:invisible}
\end{figure}

\begin{corollary}[Invisibility with open-neighborhood causality]\label{cor:inviscausal}
On any fixed finite exterior field interval $[0,P_h]$, there are infinite-dimensional families of distinct parity-invariant Lagrangians with identical RN--AdS geometry, restricted equilibrium thermodynamics, horizon and asymptotic optical factors, and the boundary geometric-optics data of Theorem~\ref{thm:invisibility}, causal in an open constitutive neighborhood of the exterior branch.
\end{corollary}
\begin{proof}
Choose $\mathcal G_0=a-cP^2$ with $c>0$ and $a>P_h+cP_h^2$ and set $\kappa_0=(\mathcal G_0-P)/(\mathcal G_0+P)$. The potential has a finite global maximum by the preceding asymptotic argument. Since it vanishes at the horizon, select a compact interval $I_{\rm hid}$ strictly between the horizon and a maximizing radius, where $U_0$ is separated from the maximum by a positive gap. Let $\delta\mathcal G$ be any smooth function supported in the image of the interior of $I_{\rm hid}$ under $P(r)$, extended evenly to negative $P$. Set $\mathcal G_{\rm pert}=\mathcal G_0+\delta\mathcal G$. For sufficiently small $C^2$ norm of $\delta\mathcal G$, $\mathcal G_{\rm pert}>|P|$ and $\mathcal G_{\rm pert}''<0$ on a neighborhood of the finite field segment; Proposition~\ref{prop:suff} yields open-neighborhood causality. For sufficiently small $C^0$ norm of $\delta\mathcal G$, the perturbed potential stays below the original maximum on $I_{\rm hid}$. Outside $I_{\rm hid}$ it is identical. Theorem~\ref{thm:invisibility} then applies, and the profile is unchanged near the horizon and infinity. The admissible small perturbations form an infinite-dimensional set in the space of smooth functions supported in the selected interval. Since Eq.~\eqref{eq:inverseF} is injective in $\kappa$, nonzero distinct perturbations give genuinely distinct second jets. The proof does not require the second polarization to have the same critical angle as the first, only that all members of the family share each polarization's data. Figure~\ref{fig:invisible} gives an even perturbation with strict concavity, supported entirely below the common barrier. The perturbation is negative, so its potential cannot create a higher maximum.
\end{proof}

\subsection{Travel time and constitutive recovery}\label{sec:time}
For each monotonically radial segment of an equatorial ray, Hamilton's equations give
\begin{align}
 \frac{\dd t}{\dd r}&=\frac{s_r}{f\sqrt{1-b^2U_i}},\qquad
 \left|\frac{\dd t}{\dd r}\right|=\frac{1}{f\sqrt{1-b^2U_i}},\\
 \frac{\dd\phi}{\dd t}&=\frac{bf\kappa_i}{r^2},\qquad
 \frac{\dd\phi}{\dd r}=\frac{s_r b\kappa_i}{r^2\sqrt{1-b^2U_i}}.
\end{align}
Here $s_r=\operatorname{sgn}(\dd r/\dd\lambda)=+1$ on outgoing and $-1$ on incoming segments, with future-directed affine parameter $\lambda$ and positive conserved energy. Away from turning points, the elapsed time and signed azimuthal increment on each segment are obtained by integrating $|\dd t/\dd r|\,|\dd r|$ and $b\kappa_i|\dd r|/[r^2\sqrt{1-b^2U_i}]$, respectively. The return-time integral sums both legs; the positive unwrapped angle uses $|b|$ instead of $b$. The integrable turning-point singularities are interpreted by one-sided limits. All radial rays, $b=0$, have identical travel time $\int_{r_a}^{r_b}\dd r/f$ for $r_b>r_a>r_h$. Static observer proper times are obtained by multiplying coordinate time intervals on their worldlines by $\sqrt{f(r_o)}$.

For a comparison between fixed spatial endpoints in the static exterior, Fermat's spatial metric is
\begin{equation}
 \dd\sigma_i^2=\frac{\dd r^2}{f^2}+\frac{r^2}{f\kappa_i}\dd\Omega^2.
\end{equation}

Since $\kappa_2\le1=\kappa_1$, the second Fermat length is at least the first on each common admissible spatial curve. Taking infima over the same exterior curves gives $t_{\inf,2}\ge t_{\inf,1}$, including the case of attained minima. At fixed $b$ on a common allowed monotone radial interval, the second time integrand is instead no larger than the first; the angular displacements, and thus the endpoints of the rays, may differ.

Local transverse characteristic velocities determine the second jet through Eq.~\eqref{eq:inverseF}, with $\kappa_2=v_{\perp,2}^2$ in units $c=1$. Equation~\eqref{eq:normalcharge} gives the equivalent thermal measurement. Boundary and radial travel times need not resolve this function everywhere, as Corollary~\ref{cor:inviscausal} illustrates.

\subsection{Boundary Abel inversion and analytic identifiability}\label{sec:abel}
Suppose the gravitational function $f$ and charge calibration are known, and $U=U_2$ has an outer monotone branch $r\in(r_*,\infty)$ with $U'<0$, $U(r_*)=u_*>u_0=\ell^{-2}$ and $U(\infty)=u_0$. Require that returning rays with $u_0<y=b^{-2}<u_*$ have their first turning point on this branch, and assume a simple turning point for every such $y$. These conditions hold in Theorem~\ref{thm:uniqueph}. Define the inward optical radial coordinate $\xi(r)=\int_r^\infty \dd s/f(s)$.

\begin{theorem}[Constitutive recovery on the accessible exterior]\label{thm:abel}
Exact returning travel times $\Delta t(y)$ for $u_0<y<u_*$ determine $U(r)$ uniquely on $(r_*,\infty)$, and therefore determine the normal second constitutive jet. If the recovered field states occur as horizon states of a calibrated equilibrium family satisfying Theorem~\ref{thm:pleb}, Eq.~\eqref{eq:normalcharge} also determines the normal thermal curvature at those states. Specifically, set
\begin{align}
 \mathcal T(y)&=\frac{\Delta t(y)}{2\sqrt y},& \mathcal A(u)&=\frac{|\dd r/\dd u|}{f(r(u))},\\
 \mathcal T(y)&=\int_{u_0}^y\frac{\mathcal A(u)\dd u}{\sqrt{y-u}},&
 \xi(r(u))&=\frac1\pi\int_{u_0}^u\frac{\mathcal T(y)\dd y}{\sqrt{u-y}}.\label{eq:abel}
\end{align}
The normal constitutive curvature $\mathcal F$ is then obtained from $\kappa_2=U/W$ and Eq.~\eqref{eq:inverseF}; the corresponding normal charge curvature follows from Eq.~\eqref{eq:normalcharge}, evaluated in the calibrated family at the same field state.
\end{theorem}
\begin{proof}
The positive elapsed-time integral on each half of the ray gives $\mathcal T(y)$ after the substitution $u=U(r)$, using $|\dd r/\dd u|$; the incoming and outgoing contributions are equal. In particular $\mathcal A=\dd \xi/\dd u>0$. At infinity $U-u_0\sim r^{-2}$, $\xi\sim\ell^2/r$, so $\mathcal A\sim\ell^2/(2\sqrt{u-u_0})$ for the smooth Maxwell limit. The singularity is integrable, and interior turning points are simple. Integrating $\mathcal T(y)/\sqrt{u-y}$ and exchanging nonnegative integrals, the inner integral is
\begin{equation}
\int_v^u\frac{\dd y}{\sqrt{(y-v)(u-y)}}=\pi.
\end{equation}
This proves Eq.~\eqref{eq:abel} with $\xi(\infty)=0$, or $\mathcal A=\pi^{-1}\partial_u\int_{u_0}^u \mathcal T(y)\dd y/\sqrt{u-y}$. The known strictly decreasing $\xi(r)$ can be inverted, giving $r(u)$ and then $U(r)$. The remaining algebraic inversions are injective for $P>0$. No continuation across a stationary point of $U$ has been assumed.
The inverse also obeys a quantitative stability bound in the reconstructed coordinate. For two data sets, labeled $(a)$ and $(b)$, with a common time and impact-parameter calibration on a common monotone range, with common $u_0$ and bounded difference $\delta \mathcal T$, Eq.~\eqref{eq:abel} yields
\begin{equation}\label{eq:abelstability}
 |\delta \xi(u)|\le \frac{2}{\pi}\sqrt{u-u_0}\,\|\delta \mathcal T\|_{L^\infty(u_0,u)}.
\end{equation}
This follows by integrating the positive Abel kernel. Conversion to $r$ is locally Lipschitz on compact radial intervals with bounded $f$, and conversion from $r(u)$ to $U(r)$ requires the corresponding $U(r)$ branches to be uniformly Lipschitz on a common compact radial interval (equivalently, $|{\dd r/\dd u}|$ bounded away from zero on the relevant branches). More explicitly, let $I$ be a compact radial interval where the two reconstructed branches are defined, and let $J_u=[u_a,u_b]\subset(u_0,\min\{u_*^{(a)},u_*^{(b)}\})$ contain both values $U^{(a)}(r)$ and $U^{(b)}(r)$ for $r\in I$. Suppose the two inverse images $r^{(a)}(J_u)$, $r^{(b)}(J_u)$ and the interval $I$ all lie in a compact exterior interval $I_+$ on which $f\le f_+$, $W\ge W_->0$, $P\ge P_->0$, and $|(U^{(b)})'|\le L_+$. Then $|r^{(a)}(u)-r^{(b)}(u)|\le f_+|\delta \xi(u)|$ by the mean value theorem for the known radial coordinate. For $r\in I$, evaluate this at $u=U^{(a)}(r)$ and use the Lipschitz bound on $U^{(b)}$ to control $|\delta U(r)|$. Since $\partial \mathcal F/\partial\kappa=-2/[P(1+\kappa)^2]$ at fixed $P>0$ and $\kappa=U/W>0$, one obtains
\begin{equation}\label{eq:Fstability}
 \|\delta \mathcal F\|_{L^\infty(I)}\le\frac{4 f_+L_+\sqrt{u_b-u_0}}{\pi P_-W_-}\|\delta \mathcal T\|_{L^\infty(u_0,u_b)}.
\end{equation}
The bound assumes common metric, charge calibration, and uniform regularity of the two inverse branches on the stated intervals. It is not uniform as $P\to0$ and gives no stability of analytic continuation.
\end{proof}
The unwrapped positive angular increment is not an independent function when the same branch and the impact parameter are calibrated:
\begin{align}
 \frac{\Delta\phi(y)}2&=\int_{u_0}^y\frac{u \mathcal A(u)\dd u}{\sqrt{y-u}},\\
 \Delta\phi(y)&=\sqrt y\,\Delta t(y)-\int_{u_0}^y \mathcal T(v)\dd v.\label{eq:anglerel}
\end{align}

Writing $u=y-(y-u)$ and integrating $\mathcal T(v)$ gives Eq.~\eqref{eq:anglerel}; angular data modulo $2\pi$ require winding calibration. Abel inversion and the loss of geodesic access at circular orbits are established features of AdS metric reconstruction \cite{Hammersley2006,Bilson2008,Bousso2013}. With the gravitational function fixed, the inverse instead determines an electromagnetic curvature and its associated thermal derivative. In the unique-barrier class the capture threshold and return times characterize the accessible branch. For potentials with additional barriers, the monotone inversion is restricted to the outer branch up to its first stationary point. Rays at other impact parameters may probe deeper regions. Smooth constitutive modifications beneath a global optical barrier remain invisible under the hypotheses of Theorem~\ref{thm:invisibility}.

\begin{corollary}[Analytic versus smooth identifiability]\label{cor:analytic}
For two profiles real analytic on the same connected interval $0<P<P_h$, satisfying the hypotheses of Theorem~\ref{thm:abel}, equality of the calibrated returning times on the full outer monotone range (with a common threshold) implies equality of $\mathcal F$ throughout $0<P<P_h$. If regular at the endpoints, the equality extends there by continuity. Higher normal jets are not determined.
\end{corollary}
\begin{proof}
The Abel inverse determines the same $\mathcal F$ on a nonempty open exterior interval. The real-analytic identity theorem extends equality throughout the connected interval. The action comparison of Sec.~\ref{sec:dynamics} shows that higher normal jets remain invisible to the characteristic data. Analyticity of $\mathcal F$ does not imply analyticity of the entire constitutive Lagrangian or give a stability estimate.
\end{proof}

The compactly supported perturbations in Corollary~\ref{cor:inviscausal} are smooth but not real analytic. The analytic identity theorem requires exact equality on an open interval; it provides no stability of continuation from noisy or discrete observations. Higher-order completions remain free even within the analytic class: adding a positive $S^4$ term to an analytic finite-domain representative with positive strong-field margin preserves its first and second jets, adds a positive-semidefinite Hessian, and retains the strong-field and regularity conditions on a sufficiently small open neighborhood of the compact branch.

\section{Discussion and Scope}\label{sec:discussion}

The thermodynamic reconstruction relies on information contained in an equilibrium family rather than in an individual black-hole solution. Independent charge variations probe constitutive directions that a fixed-charge branch cannot resolve. This distinction explains how theories with identical backgrounds and restricted equilibrium observables can differ in their linearized dynamics. Within a fixed-first-jet class, the normal constitutive curvature characterizes this difference at quadratic order, while higher normal derivatives distinguish theories beyond the linearized approximation.

The distinction between background causality and causality in an open field neighborhood is equally important. A black-hole exterior samples only a subset of the constitutive domain, and admissibility on that subset need not imply a causal extension to arbitrarily large fields. Global rigidity is therefore a restriction on the electromagnetic theory itself rather than on the exterior geometry alone. Conversely, finite-domain causality admits optical scales and trapping structures that have no counterpart in the gravitational null geometry. Saturation of the Maxwell critical-temperature bound does not require Maxwell propagation in both polarizations. This statement concerns local isothermal criticality; phase coexistence remains governed by the global competition between equilibria in the chosen ensemble.

The interpretation of optical measurements depends on which quantities are held fixed and which regions are accessible. Travel times at fixed spatial endpoints and at fixed impact parameter describe different propagation problems, while physically measured angles refer to the ray tangent rather than the wave normal. At the AdS boundary, optical barriers limit constitutive identifiability much as they restrict bulk metric reconstruction \cite{Hammersley2006,Bilson2008}. For exact data, real analyticity extends curvature uniqueness beyond the accessible branch, but provides neither stability of analytic continuation nor information about higher normal constitutive derivatives.

The quadratic bulk action provides a natural starting point for investigating whether wave observables can distinguish constitutive responses that remain inaccessible to returning rays. Previous analyses of stability in Einstein--NLED \cite{NLEDReviewMorenoSarbach2003,NLEDReviewNomuraYoshidaSoda2020,NLEDReviewDeFeliceTsujikawa2025} and of quasinormal spectra and parity splitting \cite{NLEDReviewChaverra2016,NLEDReviewNomuraYoshida2022,NLEDReviewFathiGuzmanVillanueva2026} provide a framework for studying the coupled metric--electromagnetic perturbations on the common background. Such an investigation could determine whether stable optical trapping leaves a corresponding spectral signature and how far the constitutive degeneracy of equilibrium extends into the wave dynamics. Characteristic causality, radial ray stability, and dynamical stability are, however, distinct physical conditions.

\section{Conclusions}\label{sec:conclusions}

For the class of black holes considered here, knowledge of the equilibrium geometry is not equivalent to knowledge of the underlying electrodynamics. The charge dependence of the Hawking temperature provides access to constitutive information that is absent from an individual equilibrium solution. The electromagnetic characteristic structure can therefore be reconstructed from thermodynamics without prescribing the Lagrangian in advance, provided that the independent charge responses are known.

Causality constrains the remaining constitutive freedom without necessarily eliminating it. The distinction between rigidity on complete affine lines and admissibility on finite field intervals is essential in this respect. The critical-temperature bound $0<\pi r_c T_c\leq 1/3$ illustrates a related distinction: saturation fixes a particular characteristic response without requiring the full electromagnetic dynamics to coincide with Maxwell theory. Neither agreement with Maxwell at criticality nor knowledge of the gravitational geometry is sufficient to establish electromagnetic equivalence.

The limitations of constitutive reconstruction are particularly evident on the equal-charge RN--AdS exterior. Differences in the electromagnetic theory can remain invisible to boundary returning rays even when they occur outside the event horizon and the gravitational geometry is known exactly. This ambiguity persists for exact optical data in the smooth causal class. Real analyticity restores uniqueness of the normal curvature throughout the common connected field interval, but not of the higher constitutive derivatives. Even complete knowledge of the electromagnetic characteristics along the equilibrium branch does not uniquely determine the field theory that sustains it.

\section*{Data Availability}

The numerical data and computational scripts supporting the results presented in this work are available from the author upon reasonable request.

\section*{Conflicts of Interest}

The author declares no conflicts of interest.

\appendix
\section{Direct derivation of the two transverse characteristic roots}\label{app:genericoptics}
Work in a local inertial frame with aligned background fields $\bm E=E\widehat{\bm z}$ and $\bm B=B\widehat{\bm z}$. For a perturbation propagating along $x$, Gauss's law gives $\delta E_x=0$ on a regular patch with $\LH_S\ne0$. Write $\delta\bm E=(0,E_y,E_z)$ and $n=k/\omega$. The Bianchi equation gives $\delta\bm B=(0,-nE_z,nE_y)$. The constitutive laws are
\begin{equation}
\bm D=\LH_S\bm E+\LH_P\bm B,\qquad
\bm H=\LH_S\bm B-\LH_P\bm E.
\end{equation}
Write $\delta S=EE_z-BnE_y$, $\delta P=BE_z+EnE_y$. Then $\delta \LH_S=\LH_{SS}\delta S+\LH_{SP}\delta P$ and $\delta \LH_P=\LH_{SP}\delta S+\LH_{PP}\delta P$. The Fourier Amp\`ere equation $\delta\bm D=-n\widehat{\bm x}\times\delta\bm H$ reduces to $\LH_S(1-n^2)E_y+n(-B\delta \LH_S+E\delta \LH_P)=0$ and $\LH_S(1-n^2)E_z+E\delta \LH_S+B\delta \LH_P=0$. The constant $\LH_P$ terms cancel against the Bianchi equation. Substitution yields the homogeneous transverse system

\begin{equation}\label{eq:optmatrix}
\begin{pmatrix}
\LH_S(1-n^2)+n^2 \mathcal U&-n \mathcal C\\
-n \mathcal C&\LH_S(1-n^2)+\mathcal V
\end{pmatrix}
\begin{pmatrix}E_y\\E_z\end{pmatrix}=0,
\end{equation}
with
\begin{align}
\mathcal U&=B^2\LH_{SS}-2EB\LH_{SP}+E^2\LH_{PP},\\
\mathcal V&=E^2\LH_{SS}+2EB\LH_{SP}+B^2\LH_{PP},\\
\mathcal C&=EB(\LH_{SS}-\LH_{PP})+(B^2-E^2)\LH_{SP}.
\end{align}
The determinant condition is
\begin{equation}\label{eq:optquartic}
[\LH_S(1-n^2)+n^2\mathcal U][\LH_S(1-n^2)+\mathcal V]-n^2\mathcal C^2=0.
\end{equation}
The determinant is quadratic in $n^2$ on a nondegenerate patch and gives the two transverse Fresnel factors \cite{ObukhovRubilar2002,Abalos2015}. Its coefficients use the invariant Hessian reconstructed by Eq.~\eqref{eq:invariantHess}.

For a nonzero aligned background, the field two-form is invariant under axial rotations and boosts along the field direction. Each regular quadratic factor therefore has the form $-\omega^2+k_\parallel^2+\kappa_\pm k_\perp^2=0$, up to a nonzero multiplier. This expression determines the full local cone from the transverse factor. At the horizon it is evaluated in a regular radially freely falling tetrad or by a limit from the exterior. In minimally coupled Einstein--NLED, gauge fixing leaves the metric with its own second-order principal part. The matter--gravity mixed terms have lower derivative order, so the electromagnetic symbol above governs the matter polarizations.

\section{Generalized characteristic determinant}\label{app:nonCX}
The aligned Lagrangian Hessian is
\begin{align}
\LH_{EE}&=\LH_S+E^2\LH_{SS}+2EB\LH_{SP}+B^2\LH_{PP},\\
\LH_{EB}&=\LH_P-EB \LH_{SS}+(E^2-B^2)\LH_{SP}+EB \LH_{PP},\\
\LH_{BB}&=-\LH_S+B^2\LH_{SS}-2EB\LH_{SP}+E^2\LH_{PP}.
\end{align}
The electric Legendre Hessian is
\begin{equation}
\mM=\begin{pmatrix}\LH_{EE}^{-1}&-\LH_{EB}/\LH_{EE}\\-\LH_{EB}/\LH_{EE}&-\LH_{BB}+\LH_{EB}^2/\LH_{EE}\end{pmatrix}.
\end{equation}
In terms of $\mathcal U,\mathcal V,\mathcal C$ from Appendix~\ref{app:genericoptics}, direct expansion gives the exact polynomial identity
\begin{equation}\label{eq:detproof}
\LH_S\,\LH_{EE}\det(\kappa\mA-\mM)=\bigl[\LH_S(\kappa-1)+\mathcal U\bigr]\bigl[\LH_S(\kappa-1)+\kappa\mathcal V\bigr]-\kappa\mathcal C^2.
\end{equation}
Multiplication of Eq.~\eqref{eq:optquartic} by $\kappa^2$ with $n^2=1/\kappa$ gives the right-hand side of Eq.~\eqref{eq:detproof}. Hence Eq.~\eqref{eq:opticpencil} is the linearized characteristic equation, including magnetoelectric mixing. For $\LH_S>0$, the matrix $\mA$ is positive definite and the generalized eigenvalues are real, with coincident roots allowed. At $\LH_S=0$, this matrix parametrization is singular. The covariant symbol in Eq.~\eqref{eq:constitvariation} remains the appropriate starting point wherever the constitutive derivatives exist.

\section{Causality test for a regular aligned patch}\label{app:causal}
With the notation of the previous appendices, $\LH_{EE}=\LH_S+\mathcal V$, $\LH_{EB}=\LH_P-\mathcal C$, $\LH_{BB}=-\LH_S+\mathcal U$. If $\LH_S>0$ and $\LH_S+\mathcal V>0$, the matrix $\mA-\mM$ has the exact entries
\begin{align}
 (\mA-\mM)_{11}&=\frac{\mathcal V}{\LH_S(\LH_S+\mathcal V)},\\
 (\mA-\mM)_{12}&=-\frac{\LH_P\mathcal V+\LH_S\mathcal C}{\LH_S(\LH_S+\mathcal V)},\\
 (\mA-\mM)_{22}&=\mathcal U+\frac{\LH_P^2}{\LH_S}-\frac{(\LH_P-\mathcal C)^2}{\LH_S+\mathcal V}.
\end{align}
Its determinant is $(\mathcal U\mathcal V-\mathcal C^2)/[\LH_S(\LH_S+\mathcal V)]$, while $\det\mM=(\LH_S-\mathcal U)/(\LH_S+\mathcal V)$. The quantities $\mathcal U,\mathcal V,\mathcal C$ are obtained from the invariant Hessian by a congruence using two orthogonal vectors $(-B,E)$ and $(E,B)$, with an immaterial sign for $\mathcal C$. Hence when $E^2+B^2>0$, positivity of that Hessian is equivalent to $\mathcal U,\mathcal V\ge0$ and $\mathcal U\mathcal V\ge \mathcal C^2$. If $\mathcal V>0$, the leading minor and determinant of $\mA-\mM$ establish the equivalence with positive semidefiniteness; if $\mathcal V=0$, positivity requires $\mathcal C=0$ and $\mathcal U\ge0$ directly. Also $\mM>0$ is equivalent to $\LH_S-\mathcal U>0$ since $\mM_{11}>0$. By Theorem~\ref{thm:rayleigh}, these conditions are precisely $0<\kappa_i\le1$ on this regular aligned patch. The symmetry argument extends the transverse result to the full cones. At a zero electromagnetic tensor the Maxwell-normalized linearization is Maxwell (a constant axion term does not affect the principal symbol). Nonzero null fields also have $S=P=0$ but are not represented by an aligned finite tetrad. The invariant-plane regularity and convexity statements extend by continuity of invariant derivatives, not by treating such null tensors as zero. In the Maxwell-matching class at the origin, the Hessian has only $\LH_{SS}=\mathcal F(0)\ge0$. Directly linearizing gives the Maxwell cone and the rank-one null deformation of its contravariant metric $g^{\mu\nu}-\mathcal F(0)T_{\rm Max}^{\mu\nu}$, with $T_{\rm Max}^{\mu\nu}=a\,k^\mu k^\nu$, $a\ge0$ and $k$ null. The determinant is unchanged and the inverse is $g_{\mu\nu}+\mathcal F(0)a k_\mu k_\nu$; its null tangent is gravitationally causal. The general nonzero-null case outside this subclass is not needed for the theorems. See also Ref.~\cite{GoulartPhoton2024}. This gives a direct check of the sufficiency used in Proposition~\ref{prop:suff}; coincident and luminal factors are allowed. In the non-null aligned frame the two Lorentzian cones share a timelike covector, as is evident from their dispersion factors. The intersection criterion of Abalos et al. \cite{Abalos2015} then supplies symmetric hyperbolicity of the electromagnetic subsystem in their regular formulation; neither this nor positivity of the optical factors alone proves global well-posedness, mode stability or nonlinear stability of the coupled gravitational problem.

\bibliography{references}
\end{document}